\documentclass{article}
\usepackage{amsmath}
\usepackage{amssymb}
\usepackage{adjustbox}
\usepackage{tikz}
\usetikzlibrary{quantikz2}
\usetikzlibrary{arrows.meta}
\usepackage{cite}
\usepackage{bbm}
\usepackage{graphicx}
\usepackage{booktabs}
\usepackage[colorlinks=true, linkcolor=blue!60!black, citecolor=green!40!black, urlcolor=blue!60!black,
            bookmarksnumbered=true]{hyperref}
\begin{document}

\title{Palindromic Dirac Walks: Quantum Circuits for Atoms and Molecules}
\date{}
\author{S. F. Kerstan, N. Hegemann\\[2mm]
\small JoS QUANTUM GmbH, 60327 Frankfurt am Main, Germany\\[1mm]
\small\texttt{\{sven.kerstan, niklas.hegemann\}@jos-quantum.de}}
\maketitle

\begin{abstract}

We show that Dirac quantum walks, which evolve spinors on a lattice in discrete steps, can simulate atoms and molecules in three dimensions, including their dynamics and their interaction with classical and quantum light.
The key is the order of the operations in one step. We prove that in three dimensions a walk with one mass rotation per step has the structure of the Dirac equation if and only if this order is a palindrome, and that such a palindromic walk has a mass gap, in which bound states can live, in any number of dimensions.
We implement the walks as quantum circuits and simulate them on classical computers.
With 26 qubits we obtain the correct shell structure of the hydrogen atom up to the $3d$ orbitals and the fine structure of the $2p$ orbitals.
With 24 qubits we follow the transition $2p\to1s$ of hydrogen with the emission of a photon.
With 28 qubits we find the ground state of the helium atom with its two interacting electrons, and with 32 qubits the bond stretching, dissociation and ionisation of an H$_2^+$ ion with moving nuclei in an intense laser pulse.
To the best of our knowledge, these are the first results, for any kind of quantum circuit approach, which produce in three dimensions the orbitals of hydrogen, a transition between them or a molecule with moving nuclei.
The number of qubits grows linearly and the number of gates of one step quadratically with the number of particles.

\end{abstract}

\section{Introduction: the simplest Dirac walk in three spatial dimensions}
\label{sec:intro}
We introduce a class of models for simulating a wide range of atomic and molecular processes. These models have straightforward implementations in terms of quantum circuits, which can be thought of as the basic programming language for quantum computers \cite{nielsenChuang}.\\
The models are Quantum Random Walks, a class of processes which have been studied in the field of quantum computing for a long time \cite{kempe,venegasAndraca}. The Dirac walks we treat here can also be understood as a discretisation scheme for solving the Dirac equation on quantum
computers \cite{laFlamme}, or as generalisations of Feynman's checkerboard model \cite{feynmanHibbs} to three (or more) spatial dimensions.\\
Atoms, molecules and ions are the building blocks for chemical and physical processes and are bound states of nuclei and electrons. So any method for simulations involving those building blocks must support bound states. Earlier work on Dirac walks
in $D=3$ \cite{bialynickiBirula,arrighi,laFlamme,miyashita} did not discuss bound states. 
From a theoretical perspective, our most important contribution is the description of Dirac walks in three (or more) dimensions which support bound states and follow the correct Dirac dynamics. Our key ingredient to achieve this is a palindromic structure of the walk, that is,
the product of operators that define the walk remains identical when the order of the operators is reversed. A palindromic Dirac walk had appeared in the literature before, in the Appendix of \cite{laFlamme}, as one of several ways of increasing the accuracy of the
non-palindromic discretisation discussed in the body of that paper. That a palindromic structure implies the correct Dirac dynamics and enables bound states had, to our knowledge, not been noticed. Another related work is \cite{miyashita}, where the kinetic step of Dirac
walks was taken in momentum space instead of position space. There, the walk structure is not palindromic, and bound states were not discussed.
Circuits for a related scheme for the Dirac equation in three dimensions, the quantum lattice Boltzmann method, were given in \cite{sawant}, again without bound states.\\
From a practical perspective, the examples we have simulated on classical computers show that Dirac walks with 24 to 32 qubits reproduce bound states and dynamics of atoms and molecules in three dimensions. We hope that larger simulations, for which no reliable classical
approximations exist, will eventually be run on fault-tolerant quantum computers.\\
The paper is organised as follows. After motivating Dirac walks and describing their structure in terms of ``letters'', we introduce Dirac walks with bound states in Section~\ref{sec:bound}. We then show in Section~\ref{sec:nogap} that the simplest Dirac walk has no bound states, while the simplest palindromic walk does as
shown in Section~\ref{sec:palindrome}. We then explain how variable step sizes can be implemented in Section~\ref{sec:fourier}, and how a potential, such as an electric potential, can be introduced in the walks, in Section~\ref{sec:potential}. Section~\ref{sec:mirror} shows
that in three dimensions a walk with a single mass letter has the correct Dirac structure if and only if it is palindromic. Sections~\ref{sec:conditions} and \ref{sec:units} give the conditions on the parameters for bound states to be present and show how to translate
quantities from the walk simulation into physical units. Section~\ref{sec:multi} discusses Dirac walks with several walkers. The two issues we address are the copies of walkers, known as ``doublers'' in lattice gauge theory, and the Wilson letter that removes them
(Section~\ref{sec:wilson}), and negative-energy states (Section~\ref{sec:negative}). In Section~\ref{sec:light} we add the coupling to a classical field and to a photon.
Every letter is given with its quantum circuit where it is defined. Section~\ref{sec:implementation} counts the gates of these circuits and explains their advantage in memory and in the number of operations over classical simulations (Section~\ref{sec:circuits}), and describes how we simulate them on classical computers (Section~\ref{sec:numerics}).
Section~\ref{sec:results} demonstrates that the circuits do have the described properties, with examples that are small enough to be simulated on classical computers: the hydrogen atom, whose lowest energy levels are reproduced to a few percent with $26$ qubits
(Section~\ref{sec:hydrogen}), its transition from $2p$ to $1s$ with the emission of a photon (Section~\ref{sec:decay}), the helium atom (Section~\ref{sec:helium}), and the H$_2^+$ ion with moving nuclei in a strong laser pulse (Section~\ref{sec:h2plaser}).

\subsection{The simplest Dirac walk and how to find it}
We start by motivating Dirac quantum walks by starting from the standard Dirac Hamiltonian in the continuum.\\
Recall that the Dirac Hamiltonian $H_D$ is given by
 \begin{equation}
H_D=\mathbf p\cdot\boldsymbol\alpha + m\beta
\end{equation}
where $\mathbf p$ is the momentum vector, $\boldsymbol \alpha$ is a vector containing Dirac matrices (in three dimensions the usual $\alpha_x,\alpha_y,\alpha_z$), $\beta$ is the last Dirac matrix, and $m$ is the particle mass. In units with $\hbar=c=1$, the time evolution operator in the continuum for one unit
of time therefore is $U_D = e^{-iH_D}$ and the simplest candidate for a Dirac quantum walk is the first-order splitting of it, which in $D=3$ gives
\begin{equation}
U_D= e^{-iH_D} \approx \underbrace{e^{-ip_x\alpha_x}}_\text{$:= \mathcal X$}  \underbrace{e^{-ip_y\alpha_y}}_\text{$:= \mathcal Y$}  \underbrace{e^{-ip_z\alpha_z}}_\text{$:=\mathcal Z$}   \underbrace{e^{-im\beta}}_\text{$:=\Theta$} =\mathcal{XYZ}  \Theta .
\label{eq:simplest}
\end{equation}
We call the $e^{-ip_a\alpha_a}$ ``hop operators'' and $\Theta$ the mass operator. We will often refer to those operators as ``letters'' and to the product of letters, which makes up $U$, as the ``word''. So the simplest (free) Dirac walk is defined by the word $\mathcal{XYZ} \Theta$. Note that
throughout this paper, we use the operator ordering as seen in a quantum circuit, so $\mathcal{XYZ} \Theta$ applies $\mathcal X$ first, then $\mathcal Y$ and so on.\\
It turns out that each of the operators in the sequence -- and therefore the sequence as a whole -- has a very simple, exact implementation in terms of the elementary gates used in quantum computing. While this is obvious for the mass operator, it may be surprising at first sight
regarding the hop operators, but each hop operator is realised not just approximately, but exactly, by a conditional integer shift of the position state of the walker: the part of the state with eigenvalue $+1$ of $\alpha_a$ moves one lattice site forward along the axis $a$, and
the part with eigenvalue $-1$ moves one site back.\\
A quantum circuit implementation of this walk therefore requires two registers of qubits: one for the spinorial state, which we call the ``coin'', and one for the spatial position of the Dirac particle or ``walker''.  The size of the register for the position of the walker depends
on the number of spatial dimensions $D$ we simulate, where $N$ qubits give $2^N$ sites for one spatial direction. In the simplest implementation, the shifts are implemented modulo $2^N$ for each direction, so the domain of the simulation has periodic boundary conditions. The number of qubits for the coin register
depends on the number of spatial dimensions we simulate and follows from the representation theory for Dirac spinors -- for $D=3$, a Dirac spinor has four complex components and therefore the coin for a Dirac walk in $D=3$ requires two qubits.\\
The walk is then implemented by conditional shifts for each spatial direction, followed by the mass operator, which is a rotation operator acting on the coin register only. This construction goes back to \cite{bialynickiBirula,arrighi} and has been described in some detail in \cite{laFlamme}, including quantum circuits
for the walk defined by the word $\mathcal{XYZ} \Theta$, and we refer the reader to that paper for details.

\section{Dirac walks with bound states}
\label{sec:bound}

\begin{figure}[t]
\centering
\begin{tikzpicture}[scale=2.2,
    band/.style={line width=2.4pt, line cap=round},
    gap/.style={line width=0.6pt, densely dashed, gray}]
  \def\thO{30} 
  \draw[-{Latex[length=2mm]}, gray] (-1.35,0) -- (1.4,0) node[right, black] {$\mathrm{Re}$};
  \draw[-{Latex[length=2mm]}, gray] (0,-1.3) -- (0,1.35) node[above, black] {$\mathrm{Im}$};
  \draw[gap] (-\thO:1) arc[start angle=-\thO, end angle=\thO, radius=1];
  \draw[gap] (180-\thO:1) arc[start angle=180-\thO, end angle=180+\thO, radius=1];
  \draw[band, red!75!black]  (\thO:1) arc[start angle=\thO, end angle=180-\thO, radius=1];
  \draw[band, blue!75!black] (180+\thO:1) arc[start angle=180+\thO, end angle=360-\thO, radius=1];
  \draw[thin] (0,0) -- (\thO:1);
  \draw[thin] (0,0) -- (-\thO:1);
  \draw[->, thin] (0.38,0) arc[start angle=0, end angle=\thO, radius=0.38];
  \node at (\thO/2:0.55) {$\theta_0$};
  \foreach \b in {4,7,14} \fill (\thO-\b:1) circle (0.9pt);
  \draw[->, thin] (0.52,0.42) node[left, font=\small] {bound states} -- (\thO-9:0.95);
  \fill (\thO:1) circle (0.9pt) node[above right=-1pt] {$e^{i\theta_0}$};
  \fill (-\thO:1) circle (0.9pt) node[below right=-1pt] {$e^{-i\theta_0}$};
  \node[red!75!black, align=center, anchor=south east] at (130:1.05)
       {positive band\\[-2pt]$\theta\in[\theta_0,\pi-\theta_0]$};
  \node[blue!75!black, align=center, anchor=north east] at (-130:1.05)
       {negative band\\[-2pt]$\theta\in[-\pi+\theta_0,-\theta_0]$};
  \node[gray!50!black, right, align=left] at (1.04,0.3) {mass gap\\[-2pt]$|\theta|<\theta_0$};
  \node[gray!50!black, left, align=right] at (-1.04,0.18) {$\pi$ gap};
\end{tikzpicture}
\caption{Qualitative sketch of the spectrum of the energies of the walk unitary $U$ for a single walker. Each eigenphase $\theta$ of
Eq.~\eqref{eq:eigenphase} is drawn as the point $e^{i\theta}$ (the eigenvalue of $U$ itself is the complex conjugate, $e^{-i\theta}$).
The mass gap $|\theta|<\theta_0$ separates the positive band (upper arc) from the negative band (lower arc). Bound states live in the mass gap, close to $\theta_0$.}
\label{gap}
\end{figure}
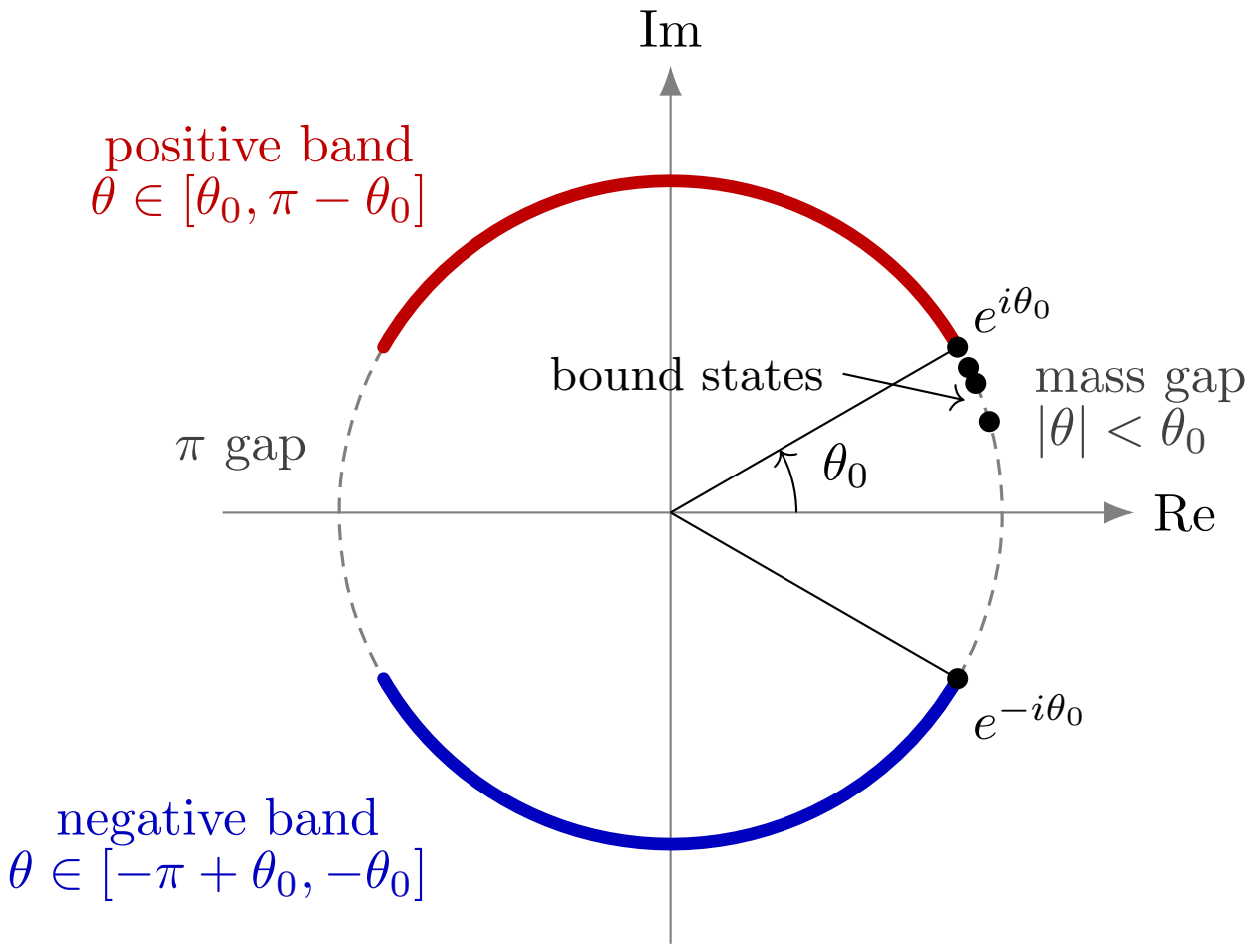

Given a time evolution operator $U$, such as the one given by Eq.~\eqref{eq:simplest}, the notion of (quasi-) energy $\theta$ is defined for an eigenstate $\psi$ of $U$ by:
\begin{equation}
U\psi = e^{-i\theta}\psi .
\label{eq:eigenphase}
\end{equation}
The discrete quantum random walks we consider are lattice models for Dirac particles. This means that the distribution of the eigen-energies should partition the unit circle into four distinct sections as in Figure~\ref{gap}: around $\theta=0$, there should be a gap in the spectrum of
eigenvalues, the mass gap. The lowest positive eigenvalue $\theta_0>0$ lives at the edge of the mass gap and $\theta_0$ is (proportional to) the rest mass of the Dirac particle. Then, there should be a band of states where states with non-zero momenta live, with the top of the band
at $\theta=\pi-\theta_0$. The other side of the circle has the same structure for ``negative energy states''. Bound states, if any exist, live just below the band edge $\theta_0$, since the bound particle has a slightly lower energy than the free particle at rest.

The important point here is that the existence of a mass gap is necessary to obtain any bound states at all -- and it is a structural property of the operator $U$.
\subsection{The simplest walk \texorpdfstring{$\mathcal{XYZ}\Theta$}{XYZ Theta} in \texorpdfstring{$D=3$}{D = 3} has no bound states}
\label{sec:nogap}

Recall the simplest Dirac quantum walk $\mathcal{XYZ}\Theta$ from Section~\ref{sec:intro}. We now demonstrate why it is not a suitable candidate for modelling bound states of Dirac particles.\\
First, to have a reference, we analyse the continuum case.  We split the free evolution operator $U$ into the sum of its hermitian and antihermitian content, with the latter part being the Dirac operator $\mathcal D$. For the continuum operator $U=e^{-iH_D}$ we find
\begin{eqnarray}
\tfrac12(U+U^\dagger)&=&\cos(H_D) = \cos\big(\sqrt{m^2+p^2}\big)\,\mathbbm 1\\
\mathcal D=\tfrac{i}{2}(U-U^\dagger)&=&\sin(H_D) \propto \mathbf p \cdot \boldsymbol \alpha + m\beta
\end{eqnarray}
so in the continuum, the lowest energy a walker can have is given by the rest mass $m$, as expected -- a gap exists, and there is space for bound states.\\
We now do the same analysis for the walk $U=\mathcal{XYZ}\Theta$. A free walk does not change the momentum of the walker, so each component $p_a$ can be treated as a number. On the lattice it is an angle: with $2^N$ sites per direction it takes the values $2\pi/2^N$ times an
integer. With the abbreviations $c_a=\cos (p_a)$ and $s_a=\sin(p_a)$, and with the index $a$ counted cyclically through $x,y,z$ (so $a+1$ is the axis after $a$), we find
\begin{eqnarray}
\tfrac 12 (U + U^\dagger) &=& \cos(m)\, c_xc_yc_z\, \mathbbm 1 + \cos(m)\, s_xs_ys_z\, \gamma_5 - i\sin(m)\, s_xs_ys_z\, \beta\gamma_5 \nonumber\\
     &&+ \sin(m) \sum_a \eta_a\, c_a s_{a+1} s_{a+2}\, \beta\Sigma_a\\
\mathcal D &=& \sin(m) \, c_xc_yc_z\,\beta + \cos(m) \sum_a s_a c_{a+1}c_{a+2}\, \alpha_a\nonumber\\
  && {}- \cos(m) \sum_a \eta_a\, c_a s_{a+1} s_{a+2}\,\Sigma_a\nonumber\\
  && {}- i\sin(m) \sum_a s_a c_{a+1} c_{a+2}\,  \beta\alpha_a,
\end{eqnarray}
where $\gamma_5=-i\alpha_x\alpha_y\alpha_z$ is the chirality matrix, $\Sigma_a=\gamma_5\alpha_a$ are the spin matrices, and $(\eta_x,\eta_y,\eta_z)=(1,-1,1)$ are signs. So the Dirac operator structurally differs from the continuum case: it contains the spin matrices
and $\beta\alpha_a$. The main point, however, is implied by the result for $U+U^\dagger$:  if we pick any of the eight points $\mathbf p = (\pm \pi/2,\pm \pi/2,\pm \pi/2)$, we find that $\left[\tfrac 12 (U + U^\dagger)\right]^2 = \mathbbm 1$, which
implies $\theta=0$ or $\theta=\pi$. So there is no mass gap and therefore bound states have nowhere to live and are ruled out. The same argument applies to $\Theta \mathcal{XYZ}$ or other permutations of the operators in this simple walk.
In \cite{guptaShort} the same eight points were found as momenta where the walk $\mathcal{XYZ}\Theta$ has no continuum limit.

\subsection{A Dirac walk in \texorpdfstring{$D=3$}{D = 3} with a mass gap: \texorpdfstring{$U=\mathcal{XYZ}\Theta \mathcal{ZYX}$}{U = XYZ Theta ZYX}}
\label{sec:palindrome}
We now show that the Dirac quantum walk
\begin{equation}
U=\mathcal{XYZ}\Theta \mathcal{ZYX}
\label{eq:palindrome}
\end{equation}
does have a mass gap and the correct structure for describing Dirac particles. Its scalar energy part is
\begin{equation}
\tfrac 12 (U+U^\dagger) =\cos(m)\cos(2p_x)\cos(2p_y)\cos(2p_z)\, \mathbbm 1
\label{eq:scalar}
\end{equation}
where the factor 2 appears because each axis is hopped twice per step, and the Dirac operator is
\begin{equation}
\begin{aligned}
\mathcal D &= \sin(m)\,\beta+\cos(m)\,\mathbf d(\mathbf p)\cdot\boldsymbol\alpha,\\
\mathbf d&=\big(\sin(2p_x)\cos(2p_y)\cos(2p_z),\;\sin(2p_y)\cos(2p_z),\;\sin(2p_z)\big),
\end{aligned}
\label{eq:dirac}
\end{equation}
with $|\mathbf d|^2=1-\prod_a\cos^2(2p_a)$, so $\mathcal D^2=\sin^2(\theta)$. So near $\mathbf p=0$,
where $\mathbf d\approx2\mathbf p$, we have a Dirac operator with momentum-independent mass $\sin(m)$, with a
speed of light $c=2$ sites per step. We write the mass angle as $m=\phi\pi$.
The band edge of this walk is $\theta_0=m$: by Eq.~\eqref{eq:scalar}, a walker at rest ($\mathbf p=0$) has $\cos(\theta)=\cos(m)$. On the lattice the parameter $m$ therefore is an angle, the phase that a walker at rest collects per step, and $m$ does not have to be
small.

Expanding Eq.~\eqref{eq:scalar} around $\mathbf p=0$ gives $\theta=\theta_0+\mathbf p^2/(2M)$ with $M=\tan(m)/4$: the energy of a slow walker is its rest energy $\theta_0$ plus the kinetic energy of a non-relativistic particle of mass $M$. We call $M$ the effective mass.
It is the mass in Newton's law. A walker with momentum $\mathbf p$ moves with the velocity $\mathbf v=\partial\theta/\partial\mathbf p=\mathbf p/M$, and a force $\mathbf F$, such as that of the electric potential of Section~\ref{sec:potential}, changes its momentum by $\mathbf F$ per step, so that $\mathbf F=M\,d^2\mathbf r/dt^2$.
The effective mass thus decides how a walker is accelerated by a potential, and with it the size and the energy of the bound states: it sets the Bohr radius and the hartree (Section~\ref{sec:units}).
In the continuum, rest energy and mass are tied together, $\theta_0=Mc^2$; on the lattice this holds only for small mass angles, since $Mc^2=\tan(m)$, so $\theta_0$ and $M$ are two separate quantities.
So this walk has the structure we need for bound states.

\begin{figure}[!t]
\centering
\newcommand{\wl}[1]{\gategroup[4,steps=1,style={draw=none,inner xsep=0pt},label style={label position=above,anchor=south,yshift=0.05cm,text height=1.6ex,text depth=0.5ex}]{$#1$}}
\begin{quantikz}[row sep=0.3cm, column sep=0.35cm]
\lstick{coin} & \qwbundle{2} & \gate{\alpha_x}\wire[d][1]{q}\wl{\mathcal X} & \gate{\alpha_y}\wire[d][2]{q}\wl{\mathcal Y} & \gate{\alpha_z}\wire[d][3]{q}\wl{\mathcal Z} & \gate{e^{-im\beta}}\wl{\Theta} & \gate{\alpha_z}\wire[d][3]{q}\wl{\mathcal Z} & \gate{\alpha_y}\wire[d][2]{q}\wl{\mathcal Y} & \gate{\alpha_x}\wire[d][1]{q}\wl{\mathcal X} & \\
\lstick{$x$}  & \qwbundle{N} & \gate{\pm1} &             &             &  &             &             & \gate{\pm1} & \\
\lstick{$y$}  & \qwbundle{N} &             & \gate{\pm1} &             &  &             & \gate{\pm1} &             & \\
\lstick{$z$}  & \qwbundle{N} &             &             & \gate{\pm1} &  & \gate{\pm1} &             &             &
\end{quantikz}

\vspace{5mm}
\begin{quantikz}[row sep=0.25cm, column sep=0.22cm]
\lstick{coin$_2$} & \targ{}   &          & \targ{}   &          &          &          &          &          &          &          &          &          & \targ{}   &          & \targ{}   & \\
\lstick{coin$_1$} & \ctrl{-1} & \gate{H} & \ctrl{-1} & \ctrl{1} & \ctrl{2} & \ctrl{3} &          &          &          & \ctrl{1} & \ctrl{2} & \ctrl{3} & \ctrl{-1} & \gate{H} & \ctrl{-1} & \\
\lstick{$x_0$}    &           &          &           & \targ{}  &          &          & \ctrl{2}\gategroup[3,steps=3,style={dashed,rounded corners,inner xsep=1pt},label style={label position=below,anchor=north,yshift=-0.2cm}]{$+1$} & \ctrl{1} & \gate{X} & \targ{}  &          &          &           &          &           & \\
\lstick{$x_1$}    &           &          &           &          & \targ{}  &          & \control{} & \targ{}  &          &          & \targ{}  &          &           &          &           & \\
\lstick{$x_2$}    &           &          &           &          &          & \targ{}  & \targ{}  &          &          &          &          & \targ{}  &           &          &           &
\end{quantikz}
\caption{One step $U=\mathcal{XYZ}\,\Theta\,\mathcal{ZYX}$ as a quantum circuit, read from left to right like the word (top), and the hop letter $\mathcal X$ for $N=3$, gate by gate (bottom). Top: the upper wire stands for the two coin qubits, the others for the position registers of $N$ qubits each; a hop letter is drawn as a box $\alpha_a$ on the coin joined to a box $\pm1$ on its register. The circuit is its own mirror image about $\Theta$. Bottom: the dashed box is the increment $x\to x+1$ modulo $2^N$.}
\label{fig:circ_step}
\end{figure}
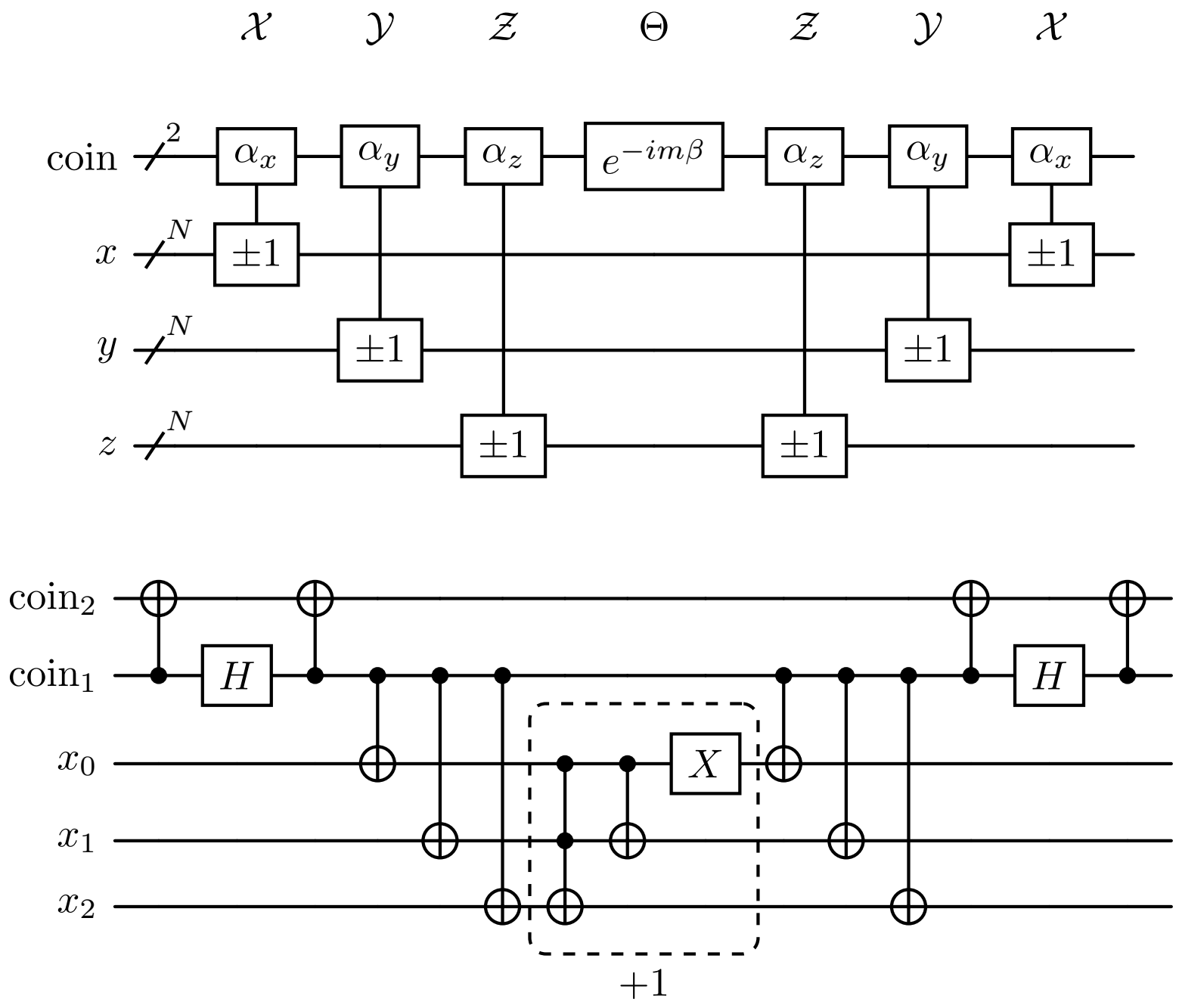
As a quantum circuit, every letter of the word is a block of gates as shown in Figure~\ref{fig:circ_step}. The two coin qubits are called coin$_1$ and coin$_2$. We write $\sigma_x$, $\sigma_y$ and $\sigma_z$ for the Pauli matrices and $\mathbbm 1_2$ for the $2\times2$ unit matrix, and use the Dirac representation of the Dirac matrices,
\begin{equation}
\beta=\sigma_z\otimes\mathbbm 1_2,\qquad \alpha_a=\sigma_x\otimes\sigma_a\quad(a=x,y,z),
\label{eq:diracrep}
\end{equation}
where the first factor of each tensor product acts on coin$_1$ and the second on coin$_2$. A position register holds its coordinate as a binary number in the qubits $x_0$ (the lowest digit) to $x_{N-1}$. In the circuit diagrams $H$ is the Hadamard gate, $X$ the NOT gate, $R_z(\vartheta)=e^{-i\vartheta\sigma_z/2}$ a rotation by the angle $\vartheta$, and $P(\vartheta)$ the phase gate that multiplies the state $|1\rangle$ by $e^{i\vartheta}$.
The circuits of the hop and mass letters are known from \cite{laFlamme}. A hop letter first changes the basis of the coin so that $\alpha_a$ becomes $\sigma_z\otimes\mathbbm 1_2$, which takes three gates: two controlled NOT (CNOT) gates and a Hadamard gate, where for $\mathcal Y$ and $\mathcal Z$ the CNOT gates are replaced by controlled $\sigma_y$ and controlled $\sigma_z$ gates. It then moves the position register of the axis $a$ one site forward or back, depending on coin$_1$: $N$ CNOT gates, one increment of the register, and the same CNOT gates again, which turn the increment into a decrement in the part of the state where coin$_1$ is $|1\rangle$. Finally it changes the basis back (Figure~\ref{fig:circ_step}, bottom). The increment is an addition. As drawn, it continues for larger $N$ with NOT gates that have more controls; it takes a number of Toffoli gates (NOT gates with two controls) proportional to $N$ when about $N$ helper qubits are available \cite{gidney}; helper qubits are qubits that a letter borrows in the state $|0\rangle$ and returns in that state. The mass letter is a single rotation of one coin qubit, $R_z(2m)$ on coin$_1$.

\subsection{The Fourier hop letter}
\label{sec:fourier}
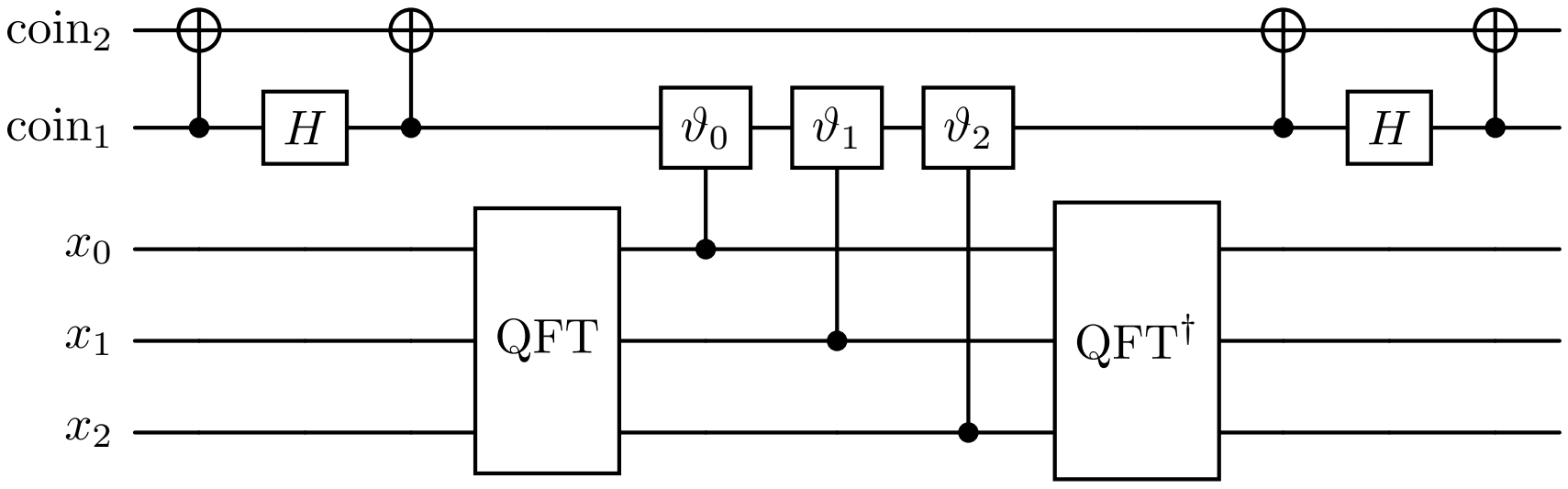
\begin{figure}[htbp]
\centering
\begin{quantikz}[row sep=0.25cm, column sep=0.3cm]
\lstick{coin$_2$} & \targ{}   &          & \targ{}   &                        &                    &                    &                    &                                & \targ{}   &          & \targ{}   & \\
\lstick{coin$_1$} & \ctrl{-1} & \gate{H} & \ctrl{-1} &                        & \gate{\vartheta_0} & \gate{\vartheta_1} & \gate{\vartheta_2} &                                & \ctrl{-1} & \gate{H} & \ctrl{-1} & \\
\lstick{$x_0$}    &           &          &           & \gate[3]{\mathrm{QFT}} & \ctrl{-1}          &                    &                    & \gate[3]{\mathrm{QFT}^\dagger} &           &          &           & \\
\lstick{$x_1$}    &           &          &           &                        &                    & \ctrl{-2}          &                    &                                &           &          &           & \\
\lstick{$x_2$}    &           &          &           &                        &                    &                    & \ctrl{-3}          &                                &           &          &           &
\end{quantikz}
\caption{Circuit diagram of the Fourier hop letter $\mathcal X_\ell=e^{-i\ell p_x\alpha_x}$ for $N=3$. The changes of basis of the coin are those of the hop letter in Figure~\ref{fig:circ_step}. QFT is the quantum Fourier transform of the register \cite{nielsenChuang}, after which the momentum is $p_x=-2\pi\kappa/2^N$ with the number $\kappa=x_0+2x_1-4x_2$ read from the register: the highest digit counts negative, so that $-\pi<p_x\le\pi$. A box $\vartheta_j$ stands for the rotation $R_z(\vartheta_j)$ of coin$_1$, controlled by the qubit $x_j$, with $\vartheta_j=-4\pi\ell\,2^j/2^N$ for $j<N-1$ and $\vartheta_{N-1}=2\pi\ell$. Every further qubit of a larger register adds one such rotation.}
\label{fig:circ_fourierhop}
\end{figure}

There is an alternative implementation of the hop letters, which is particularly useful when a simulation contains walkers of very different masses, such as the electrons and nuclei of a molecule, as in our example in Section~\ref{sec:h2plaser}.
Every hop letter is diagonal in momentum. Instead of shifting the position register, a hop can therefore be built in momentum space: a quantum Fourier transform of the position register of its axis, one rotation of the coin for every qubit of the register, controlled by that qubit, and the inverse transform (Figure~\ref{fig:circ_fourierhop}). In this form the length of the hop becomes a free parameter. We call
\begin{equation}
\mathcal X_\ell=e^{-i\ell p_x\alpha_x},\qquad \mathcal Y_\ell=e^{-i\ell p_y\alpha_y},\qquad \mathcal Z_\ell=e^{-i\ell p_z\alpha_z}
\label{eq:fourierhop}
\end{equation}
the Fourier hop letters. They move the walker by $\ell$ sites along their axis, forward or back depending on the coin, and $\ell$ does not have to be an integer (the momentum is then taken in the interval $-\pi<p_a\le\pi$). For $\ell=1$ they are the hop letters $\mathcal X$, $\mathcal Y$, $\mathcal Z$ themselves.

This construction was introduced in \cite{miyashita} for the Dirac equation in three dimensions, building on \cite{laFlamme}, in order to allow time steps of any length. In our notation, and in circuit order, the free part of the step given in \cite{miyashita}  is
\begin{equation}
U=\mathcal X_\ell\mathcal Y_\ell\mathcal Z_\ell\,\Theta\,\mathcal X_\ell\mathcal Y_\ell\mathcal Z_\ell .
\label{eq:miyashita}
\end{equation}
The axes follow in the same order, $x$, $y$, $z$, on both sides of the mass letter, so the word is not a palindrome. The step has a mass gap, but not the correct Dirac operator: it contains the spin matrices $\Sigma_a$ and the products $\beta\alpha_a$, which disappear only in the limit of small steps. Section~\ref{sec:mirror} shows that this is so for every word with a single mass letter that is not a palindrome.

If we reverse the order of the axes in the second half, the word becomes a palindrome
\begin{equation}
U=\mathcal X_\ell\mathcal Y_\ell\mathcal Z_\ell\,\Theta\,\mathcal Z_\ell\mathcal Y_\ell\mathcal X_\ell ,
\label{eq:fourierpalindrome}
\end{equation}
and the results of Section~\ref{sec:palindrome} carry over: Eqs.~\eqref{eq:scalar} and \eqref{eq:dirac} hold with $2p_a$ replaced by $2\ell p_a$, the gap is $m$, the speed of light is $c=2\ell$ sites per step, and the effective mass is $M=\tan(m)/(4\ell^2)$.

For $\ell=1/2$ this is the walk~\eqref{eq:palindrome} itself, on a smaller register. A step of Eq.~\eqref{eq:palindrome} hops every axis twice, so each coordinate of the walker stays even or odd, and the walker never leaves a sublattice of spacing two sites. A register of $N-1$ qubits per axis that numbers the sites of this sublattice, with hops of half its spacing, $\ell=1/2$, reproduces the step exactly, also with the Wilson letter of Section~\ref{sec:wilson} and the potential letter of Section~\ref{sec:potential}. It saves one qubit per axis. We use this form in Sections~\ref{sec:hydrogen} and \ref{sec:helium}, and still count lengths in sites of the full lattice: a register of $N$ qubits per axis then spans $2^{N+1}$ sites.
Because the hop length sets the effective mass, every walker can be given its own hop length: a heavy nucleus gets a short hop at a smaller mass angle, and all walkers still evolve with the same time step.

\subsection{The potential letter  \texorpdfstring{$\mathcal P$}{P}}
\label{sec:potential}
To bind a walker we need one more letter. A potential energy $V(\mathbf r)$, measured in radians per step, contributes the factor $e^{-iV}$ to the time evolution of one step. It does not move the walker and does not touch the coin, it only multiplies the amplitude at each site $\mathbf r$ by a phase. For an electron in the Coulomb potential of nuclei with the charges $Z_\nu$ at the positions $\mathbf R_\nu$, the potential letter is
\begin{equation}
\mathcal P=\exp\Big(i\alpha\sum_\nu\frac{Z_\nu}{|\mathbf r-\mathbf R_\nu|}\Big),
\label{eq:P}
\end{equation}
where $\mathbf r$ is the position of the walker, all distances are counted in sites, and $\alpha$ is the coupling constant: the phase, in radians per step, that a unit charge at a distance of one site imprints on the walker. (This $\alpha$ carries no index and is not to be confused with the Dirac matrices $\alpha_a$.) The sign in the exponent is that of an attractive potential, $V=-\alpha Z_\nu/|\mathbf r-\mathbf R_\nu|$. The walkers live on the sublattice of the sites with three even coordinates (Section~\ref{sec:fourier}), and we place every nucleus on a site with three odd coordinates, which a walker never visits: its eight nearest walker sites are all $\sqrt3$ sites away, and the phase is finite wherever the walker can be. (The walk of Section~\ref{sec:h2plaser}, with Fourier hops of a quarter site, has no such sites; its nuclei sit between the sites.) Since the lattice is periodic, the distance is taken to the nearest periodic image of the nucleus.

It matters where in the word $\mathcal P$ is inserted. When the word \eqref{eq:palindrome} is repeated step after step, $\dots\mathcal{XYZ}\,\Theta\,\mathcal{ZYX}\,\mathcal{XYZ}\,\Theta\,\mathcal{ZYX}\dots$, the sequence reads the same forwards and backwards about two kinds of points, which we call its mirror points: the centre of a step, where $\Theta$ sits, and the junction between two steps. We insert the potential at the junction,
\begin{equation}
U=\mathcal{P\,XYZ}\,\Theta\,\mathcal{ZYX}.
\label{eq:Pword}
\end{equation}
The repeated sequence still reads the same forwards and backwards about both mirror points; in this sense the step with $\mathcal P$ is a palindrome.

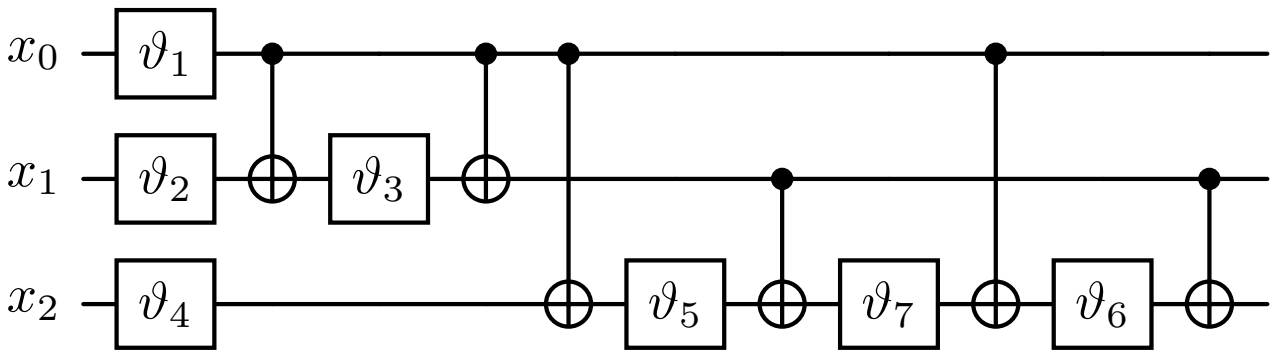
\begin{figure}[htbp]
\centering
\begin{quantikz}[row sep=0.25cm, column sep=0.22cm]
\lstick{$x_0$} & \gate{\vartheta_1} & \ctrl{1} &                         & \ctrl{1} & \ctrl{2} &                         &          &                         & \ctrl{2} &                         &          & \\
\lstick{$x_1$} & \gate{\vartheta_2} & \targ{}  & \gate{\vartheta_3} & \targ{}  &          &                         & \ctrl{1} &                         &          &                         & \ctrl{1} & \\
\lstick{$x_2$} & \gate{\vartheta_4} &          &                         &          & \targ{}  & \gate{\vartheta_5} & \targ{}  & \gate{\vartheta_7} & \targ{}  & \gate{\vartheta_6} & \targ{}  &
\end{quantikz}
\caption{Circuit diagram of a table of phases on three qubits. The register holds a number $\kappa=x_0+2x_1+4x_2$ between $0$ and $7$, and the table lists one phase $\mu_\kappa$ for each of them: the gate multiplies the state with the number $\kappa$ by $e^{i\mu_\kappa}$, up to a phase common to all states. It takes $2^3-1$ rotations and $2^3-2$ CNOT gates. A box $\vartheta_b$ stands for the rotation $R_z(\vartheta_b)$. Each rotation acts when its wire holds the parity of the qubits named by the binary digits of its index $b$, and the order of the indices on the bottom wire, $4,5,7,6$, is a Gray code: neighbours differ in one digit, hence in one CNOT gate. The angles are $\vartheta_b=-\tfrac14\sum_\kappa(-1)^{b\cdot\kappa}\mu_\kappa$, where $b\cdot\kappa$ counts the binary digits that are $1$ in both numbers. The potential letter is such a table on the $3N$ position qubits of a walker: $\kappa$ numbers the sites, and $\mu_\kappa=\alpha\sum_\nu Z_\nu/|\mathbf r-\mathbf R_\nu|$ for the site $\mathbf r$ with the number $\kappa$.}
\label{fig:circ_table}
\end{figure}

As a quantum circuit, $\mathcal P$ is one more block in front of the circuit of Figure~\ref{fig:circ_step}. It is diagonal in the position registers, and the way it is built decides the cost of a step. As a table, the phases are produced exactly by one CNOT gate and one rotation per site, when the sites are passed through in the order of a Gray code \cite{bullockMarkov} (Figure~\ref{fig:circ_table}). No helper qubits are needed, and all clamped nuclei share one table, but the number of gates grows like the number of sites, $2^{3N}$. Section~\ref{sec:several} describes the alternative, arithmetic, whose number of gates grows like $N^2$.

\subsection{Correct Dirac dynamics require palindromic Dirac walks in \texorpdfstring{$D>2$}{D > 2}} 
\label{sec:mirror}

A Dirac walk for simulations of atoms and molecules should have two important properties: first, its Dirac operator $\mathcal D$ should contain only terms proportional to $\beta$ and the $\alpha_a$, with a mass term (the term with $\beta$) that does not depend on 
the momentum, to avoid structurally wrong dynamics. Second, it should have a mass gap, so bound states have room to live.\\
Regarding the first property, we can prove a theorem:

\medskip
\noindent\fbox{\parbox{\dimexpr\linewidth-2\fboxsep-2\fboxrule\relax}{
\textbf{Theorem.} In $D=3$ dimensions, the Dirac operator $\mathcal D$ of a Dirac quantum walk with a single mass letter has the correct structure if and only if the walk is palindromic.}}
\medskip

The proof of the theorem relies only on the properties of the Dirac matrices: they anticommute pairwise and square to one. This directly implies
\begin{equation}
\beta\,e^{-ip_a\alpha_a}=e^{ip_a\alpha_a}\,\beta ,
\label{eq:betahop}
\end{equation}
so moving $\beta$ through a hop letter inverts the hop. The same holds for the Fourier hop letters, with $p_a$ replaced by $\ell p_a$. With $\Theta=e^{-im\beta}=\cos(m)-i\sin(m)\,\beta$, this implies for any walk containing exactly one mass letter
\begin{equation}
U=B\,\Theta A=\cos(m)\,BA-i\sin(m)\,\beta\hat BA ,
\label{eq:BThetaA}
\end{equation}
where $A$ and $B$ are products of hop letters and $\hat B$ is $B$ with every hop letter replaced by its inverse. We write $\tilde A$ for the product of the letters of $A$ in reverse order. The walk is palindromic, $B=\tilde A$, exactly when $\hat BA=\mathbbm 1$.

\emph{Only if.} Neither $A$ nor $B$ contains $\beta$, and in $D=3$ the sixteen products of $\beta$, $\alpha_x$, $\alpha_y$ and $\alpha_z$ are linearly independent. So all terms of $\mathcal D=\tfrac i2(U-U^\dagger)$ that contain $\beta$ come from the second term of Eq.~\eqref{eq:BThetaA}: they are $\tfrac12\sin(m)\,\big(\beta\hat BA+(\hat BA)^\dagger\beta\big)$. By the first property they must add up to a mass term that does not depend on the momentum. At $\mathbf p=0$ every hop letter is the unit matrix and the mass term is $\sin(m)\,\beta$, so at every momentum
\begin{equation}
\beta\hat BA+(\hat BA)^\dagger\beta=2\beta .
\end{equation}
Multiplying by $\beta$ and taking the trace gives $\mathrm{Re}\,\mathrm{tr}\,\hat BA=4$. But $\hat BA$ is a unitary $4\times4$ matrix: its four eigenvalues lie on the unit circle, and their real parts add up to $4$ only if all four are equal to one. Thus $\hat BA=\mathbbm 1$, and the walk is palindromic.

\emph{If.} For a palindrome, $\hat BA=\mathbbm 1$, and Eq.~\eqref{eq:BThetaA} becomes $U=\cos(m)\,\tilde AA-i\sin(m)\,\beta$.
The product $\tilde AA=L_k\cdots L_1L_1\cdots L_k$ of the hop letters $L_j$ of $A=L_1\cdots L_k$ can be built from the inside out: $L_1L_1$ has the form $a-i\mathbf d\cdot\boldsymbol\alpha$, with a real number $a$ and a real vector $\mathbf d$, and by the anticommutation relations, $L_j\,(a-i\mathbf d\cdot\boldsymbol\alpha)\,L_j$ has this form again. Hence $\tilde AA=a(\mathbf p)-i\mathbf d(\mathbf p)\cdot\boldsymbol\alpha$, and
\begin{equation}
\tfrac12(U+U^\dagger)=\cos(m)\,a(\mathbf p)\,\mathbbm 1,\qquad \mathcal D=\sin(m)\,\beta+\cos(m)\,\mathbf d(\mathbf p)\cdot\boldsymbol\alpha ,
\label{eq:palform}
\end{equation}
which is the structure of Eqs.~\eqref{eq:scalar} and \eqref{eq:dirac}. This completes the proof.\\
For $D>3$, the theorem holds, too. For odd $D$ the argument we gave above carries over unchanged. For even $D$ a complication arises for the ``only if'' direction: the smallest set of Dirac matrices obeys $\beta\propto\alpha_1\cdots\alpha_D$,
so terms with and without $\beta$ are no longer independent. We do not give the proof for this case here, but content ourselves with the observation that with a larger representation of the Dirac matrices (for example the one of the
next higher dimension, $D+1$, where we leave one of the matrices unused) the argument above works for even $D$, too.\\
The mass gap, the second property, follows as a corollary:

\medskip
\noindent\fbox{\parbox{\dimexpr\linewidth-2\fboxsep-2\fboxrule\relax}{
\textbf{Corollary.} In any number of dimensions, a palindromic Dirac quantum walk with a single mass letter has a mass gap.}}
\medskip

The ``if'' part of the proof does not use $D=3$, so Eq.~\eqref{eq:palform} holds for a palindrome in any number of dimensions. The eigenphases $\theta$ of the step then obey $\cos(\theta)=\cos(m)\,a(\mathbf p)$. Since $\tilde AA$ is unitary, we have $a^2+|\mathbf d|^2=1$ and
therefore $|a|\le1$. That means that $|\cos(\theta)|\le\cos(m)$: the mass gap is the mass angle $m$, reached at $\mathbf p=0$.
The implication goes in one direction only: the step of Eq.~\eqref{eq:miyashita} has a mass gap and is not a palindrome.\\
Finally, note that for simplicity we presented this section for the free walk with the mass letter $\Theta$. Theorem and corollary also hold for the alternative mass letter that implements the Wilson mechanism (Section~\ref{sec:wilson}), with its mass term in place of the constant one.
The argument of the proof carries over to words that include the potential letter $\mathcal P$ and the letters for the interaction with light.

\subsection{Conditions on the parameters for bound states}
\label{sec:conditions}
We presented the walk $\mathcal{XYZ} \Theta \mathcal{ZYX}$ and showed that it has a mass gap, which is a necessary condition for bound states. Now we take a closer look at the parameters of the walk.
For a single walker in a potential, the walk has three free parameters: first $N$, the number of qubits encoding the walker's position in each spatial direction, giving a periodic box of $2^N$ positions per direction, second the
mass angle, given by $\phi$ with $0<\phi<1/2$, and third $\alpha$, the coupling constant of the potential to the phase of the walker. A fourth parameter appears if we do not use the hop letters $\mathcal X$, $\mathcal Y$, $\mathcal Z$ of Eq.~\eqref{eq:simplest}, but the
Fourier hop letters $\mathcal X_\ell$, $\mathcal Y_\ell$, $\mathcal Z_\ell$ of Eq.~\eqref{eq:fourierhop} (Section~\ref{sec:fourier}), where we can choose the hop length $\ell$. It enters the conditions below through the effective mass and the speed of light,
$M=\tan(\phi\pi)/(4\ell^2)$ and $c=2\ell$ sites per step; the hop letters of Eq.~\eqref{eq:simplest} are the case $\ell=1$.\\
For a non-relativistic bound state, the Bohr radius $a_B=1/(\alpha M)$ must be resolved by the lattice and must fit into the box
\begin{equation}
1 \ll a_B = \frac{1}{\alpha M(\phi,\ell)} \ll 2^N .
\label{eq:resolve}
\end{equation}
The matching unit of energy is the hartree, $E_h=M\alpha^2$. Like every energy of the walk it is a phase per step and is measured in radians per step. The hydrogen ground state lies $E_h/2$ below the band edge $\theta_0$.
Relativistic features such as the fine structure involve a second length, the Compton wavelength
$\lambda_C=1/(Mc)$. It must be small against the Bohr radius,
\begin{equation}
\lambda_C \ll a_B \ll 2^N ,
\label{eq:compton}
\end{equation}
and their ratio is the fine-structure constant of the simulated atom, $\lambda_C/a_B=\alpha/c$ (Section~\ref{sec:units}).
The spin-orbit splitting of the levels does not require that the lattice resolves $\lambda_C$: in the hydrogen run of Section~\ref{sec:hydrogen}, $\lambda_C$ is $0.2$ sites and the splitting of the $2p$ level is still that of the Dirac equation. What it does require is that
the mass term of the Dirac operator does not depend strongly on the momentum when the step is read starting from the potential letter, as in Eq.~\eqref{eq:Pword}. This is what the placement rule of Section~\ref{sec:potential} ensures. Relativistic corrections that arise within a
distance $\lambda_C$ of the nucleus, such as the Darwin term, which shifts the $s$ levels, can only be expected to come out right for $\lambda_C\gg1$ site. We have not tested them.
Note that for small $p>0$, $p$ behaves like the relativistic momentum. On the lattice, $p$ has a ceiling, however, so a walker with constant acceleration will behave approximately classically for very small velocities, then, for small $m$, approximately as in special relativity, and
for large momenta, Bloch oscillations appear, so the velocity will decrease and eventually reverse sign.\\

\subsection{The walk \texorpdfstring{$\mathcal{P\,XYZ}\,\Theta\,\mathcal{ZYX}$}{P XYZ Theta ZYX} in physical units}
\label{sec:units}
All quantities of the walk $\mathcal{P\,XYZ}\,\Theta\,\mathcal{ZYX}$ of Eq.~\eqref{eq:Pword} follow from its free parameters: $N$, $\phi$ and $\alpha$, and the Wilson strength $w$ of Section~\ref{sec:wilson}, which does not enter any of the formulas below. The formulas belong to this word: its speed of light and its effective mass follow from its hop and mass letters through Eqs.~\eqref{eq:scalar} and \eqref{eq:dirac}, and a palindrome with other hop letters can have other values of both. The formulas are for hops of one site, which includes the Fourier form with $\ell=1/2$ when lengths are counted in sites of the full lattice. For another hop length $\ell$, with lengths in sites of the register, $c=2\ell$ and $M=\tan(\phi\pi)/(4\ell^2)$ (Section~\ref{sec:fourier}). Lengths are counted in sites, times in steps and energies in radians per step. Table~\ref{tab:units} lists the formulas and, as an example, the values of the hydrogen run of Section~\ref{sec:hydrogen}. The last four rows translate the lattice into atomic units ($a_0$ is the Bohr radius of nature, $0.529$~\AA; one atomic unit of time is $24.2$ attoseconds). One atomic unit of time is the time in which the energy $E_h$ produces a phase of one radian, so it corresponds to $1/E_h$ steps.

\begin{table}[ht]
\centering
\begin{adjustbox}{max width=\textwidth}
\begin{tabular}{llll}
\toprule
quantity & symbol & formula & example \\
\midrule
positions per direction & & $2^N$ & $256$ ($N=8$) \\
sites per direction & & $2^N$, or $2^{N+1}$ with $\ell=1/2$ & $512$ ($\ell=1/2$) \\
qubits per walker ($D=3$) & & $3N+2$ & $26$ \\
mass angle, band edge & $m=\theta_0$ & $\phi\pi$ & $0.469\,\pi$ ($\phi=15/32$) \\
coupling of the potential & $\alpha$ & free parameter & $0.03283$ \\
speed of light & $c$ & $2$ sites per step & \\
effective mass & $M$ & $\tan(\phi\pi)/4$ & $2.538$ \\
Compton wavelength & $\lambda_C$ & $1/(Mc)=2/\tan(\phi\pi)$ & $0.197$ sites \\
Bohr radius & $a_B$ & $1/(\alpha M)$ & $12$ sites ($\alpha=0.03283$) \\
hartree & $E_h$ & $M\alpha^2=1/(Ma_B^2)$ & $2.736\times10^{-3}$ rad per step \\
fine-structure constant & $\alpha_{\rm fs}$ & $\alpha/c=\alpha/2$ & $0.0164$ (nature: $0.0073$) \\
\midrule
lattice spacing & & $a_0/a_B$ & $0.083\,a_0$ \\
box length & & sites per direction $\times\,a_0/a_B$ & $42.7\,a_0$ \\
time per step & $\Delta t$ & $E_h$ atomic units of time & $0.066$ attoseconds \\
steps per atomic unit of time & & $1/E_h=Ma_B^2$ & $365.5$ \\
\bottomrule
\end{tabular}
\end{adjustbox}

\caption{The central formulas for the walk $\mathcal{P\,XYZ}\,\Theta\,\mathcal{ZYX}$ of Eq.~\eqref{eq:Pword}, in terms of its free parameters $N$, $\phi$ and $\alpha$. They do not hold for other palindromes. Example: the
hydrogen run of Section~\ref{sec:hydrogen} in the Fourier form with $\ell=1/2$, where the $2^N$ positions of the register are two sites apart and span $2^{N+1}$ sites (Section~\ref{sec:fourier}).}
\label{tab:units}
\end{table}

Two remarks help to read the table. First, a finer lattice (larger $a_B$) costs time steps as well as qubits: the number of steps per atomic unit of time grows like $a_B^2$. Second, the speed of light of the walk is fixed at two sites per step, so the fine-structure constant of the simulated atom is not a constant of nature but follows from the parameters: $\alpha_{\rm fs}=\alpha/2=\lambda_C/a_B$. In the example it is $2.2$ times larger than in nature, because the Bohr radius is only $61$ Compton wavelengths instead of $137$. Relativistic effects are then stronger than in nature (the fine structure, of order $\alpha_{\rm fs}^2E_h$, by a factor $5$), while the energies in units of $E_h$ change only at the order $\alpha_{\rm fs}^2\approx3\times10^{-4}$. The value of nature, $\alpha_{\rm fs}=1/137$, requires $a_B=137\,\lambda_C$, which is $27$ sites at $\phi=15/32$.

\section{Multi-particle states and the Wilson letter}
\label{sec:multi}

\subsection{Several walkers}
\label{sec:several}

Several walkers are simulated side by side. Each walker has its own coin and position registers, $3N+2$ qubits in $D=3$, and its own copy of the word. The words act on different registers, so they can run in parallel. The walkers interact only through the potential letter, which now acts on all position registers and also carries the repulsion between every pair of walkers $u<v$ (electrons at the positions $\mathbf r_u$, $\mathbf r_v$),
\begin{equation}
\mathcal P=\exp\Big(i\alpha\sum_{u}\sum_\nu\frac{Z_\nu}{|\mathbf r_u-\mathbf R_\nu|}-i\alpha\sum_{u<v}\frac{1}{|\mathbf r_u-\mathbf r_v|}\Big).
\label{eq:Ppair}
\end{equation}
The step operator does not change when two walkers are exchanged. An initial state that is antisymmetric under exchange, as required for electrons, therefore stays antisymmetric.

Nuclei can be walkers as well. Each walker $u$ then has its own charge $q_u$ (in units of the proton charge, $q=-1$ for an electron and $q=Z$ for a nucleus) and its own mass parameter $\phi_u$, and the potential letter consists of one factor $\exp(-i\alpha\,q_uq_v/|\mathbf r_u-\mathbf r_v|)$ for every pair of walkers $u<v$. The step operator is then symmetric only under the exchange of two walkers of the same kind, so the exchange symmetry of the initial state is chosen for each kind separately.

\begin{figure}[htbp]
\centering
\begin{quantikz}[row sep=0.3cm, column sep=0.4cm]
\lstick{$\mathbf r_u$} & \qwbundle{3N} & \gate[2]{\mathbf r_v-\mathbf r_u} &                 &                          &                          & \gate[2]{\mathbf r_v+\mathbf r_u} & \\
\lstick{$\mathbf r_v$} & \qwbundle{3N} &                                   & \gate[2]{d^2}   &                          & \gate[2]{(d^2)^\dagger}  &                                   & \\
\lstick{helper $|0\rangle$} & \qwbundle{} &                               &                 & \gate{e^{-i\alpha/d}}    &                          &                                   & \rstick{$|0\rangle$}
\end{quantikz}
\caption{One pair term of the potential letter \eqref{eq:Ppair} by arithmetic (schematic). The position of the walker $u$ is subtracted from that of the walker $v$, the squared distance $d^2=|\mathbf r_u-\mathbf r_v|^2$ is computed into helper qubits, and the phase $-\alpha/d$ is applied to them, for example by a small table on the leading binary digits of $d^2$. Then the first two operations are undone.}
\label{fig:circ_pair}
\end{figure}
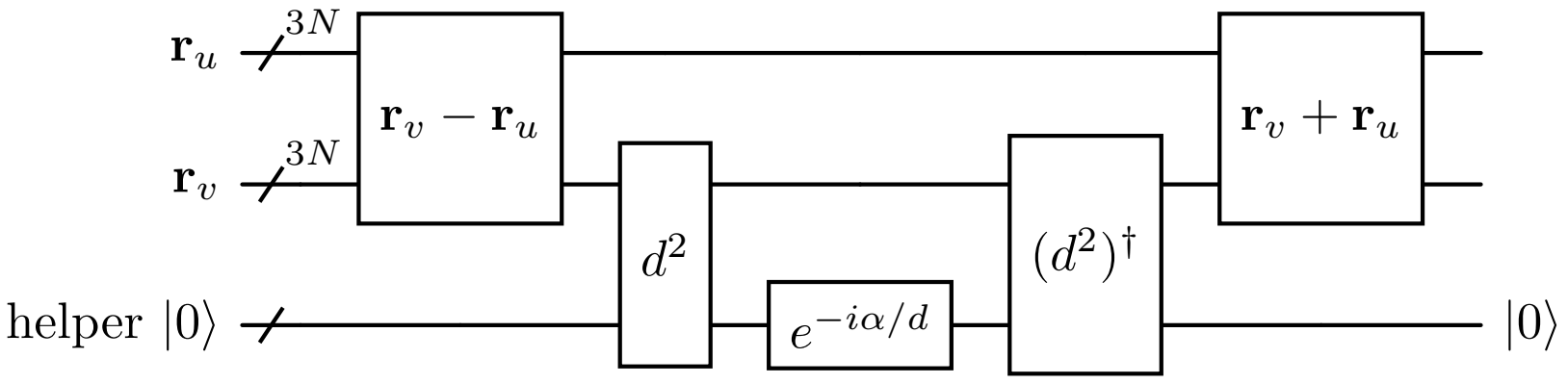

As a quantum circuit, the potential letter can be built by arithmetic instead of a table (Section~\ref{sec:potential}): the squared distance is computed into helper qubits, the phase is applied from there, and the computation is undone \cite{kassal} (Figure~\ref{fig:circ_pair}). The number of Toffoli gates grows like $N^2$ and the number of helper qubits like $N$. For the pair terms of Eq.~\eqref{eq:Ppair} this is the only practical way: the position register of one walker is first subtracted from that of the other. With arithmetic, the potential letter consists of one term for every walker and nucleus and one term for every pair of walkers, and the number of gates of each term grows like $N^2$.

Two things that are tolerable for a single walker become a problem when several walkers interact: the copies of the walker (Section~\ref{sec:wilson}) and the negative-energy states (Section~\ref{sec:negative}).

\subsection{Copies of the walker and the Wilson letter}
\label{sec:wilson}
The walk \eqref{eq:Pword} binds a walker, but it binds too many copies of it. By Eq.~\eqref{eq:scalar} the free walk has $\cos(\theta)=\cos(m)\,\prod_a\cos(2p_a)$, so it reaches its band edge $\theta_0$ wherever the product is $+1$.
This happens at $32$ momenta, and at $32$ more the product is $-1$: together these are the momenta whose components $p_a$ are all multiples of $\pi/2$. Near each of them the  walker behaves like the same particle of mass $M$, and the potential binds an orbital there. Lattice field theory knows this effect as fermion doubling \cite{wilson}.
For Dirac walks it was analysed in \cite{guptaShort}, where the copies near $\theta+\pi$ are called pseudo-doublers.
The copies are of three kinds. The first two make up the $32$ momenta with the product $+1$:
\begin{itemize}
\item{\emph{Sublattices (a factor of eight).} The walker never leaves its sublattice of spacing two sites (Section~\ref{sec:fourier}). There are eight of them, and each holds its own copy of the atom. These copies are harmless: all walkers are placed on the same sublattice.}
\item{\emph{Valleys (a factor of four).} Within one sublattice the band edge $\theta_0$ is still reached at four momenta: $\mathbf p=0$ and the three points with two components at $\pi/2$. The potential mixes these valleys, most strongly close to the nucleus.}
\item{\emph{Copies at $\theta+\pi$ (a factor of two).} At the momenta with one or three components at $\pi/2$ or $3\pi/2$ the product is $-1$. There the whole spectrum repeats, bound orbitals included, shifted by half a turn of the unit circle: it lies around the $\pi$ gap of Figure~\ref{gap}. Every state of the first two kinds has exactly one such partner.}
\end{itemize}
Eight sublattices, four valleys and the two spin states give a hydrogen atom $8\times4\times2=64$ $1s$ states near the band edge $\theta_0$ instead of two, and the copies at $\theta+\pi$ add $64$ more near $\theta_0+\pi$. A single walker still shows every level, but with too many states. With two or more interacting walkers, however, the copies lead to unphysical states and decay processes, and the shell structure of atoms, in which the $1s$ shell is full with two electrons, is lost. The copies at $\theta+\pi$ are part of this problem although they lie far away for a single walker: eigenphases are defined only up to multiples of $2\pi$, so two walkers in such copies have the same total phase as two physical ones.

So the copies have to be removed. A longer word can do this: we found, for example, a palindromic word with 28 letters that gives hydrogen without the copies (but also without fine structure). But we will use the Wilson mechanism \cite{wilson} instead, which gives the copies a larger mass and lifts them out of reach of the physical states. The mass letter $\Theta$ at the centre of the word is replaced by the Wilson letter
\begin{equation}
\mathcal W=e^{-i\,m(\mathbf p)\,\beta},\qquad m(\mathbf p)=\phi\pi+w\sum_{a}\left[1-\cos(2p_a)\right]^2 ,
\label{eq:W}
\end{equation}
so the walk becomes $U=\mathcal{P\,XYZ}\,\mathcal W\,\mathcal{ZYX}$. The mass angle $m(\mathbf p)$ now depends on the momentum of the walker, and the new parameter $w$, an angle, is the Wilson strength. Each walker has its own Wilson letter, with the same $w$ for walkers of the same kind. The letter does three things:
\begin{itemize}
\item{Near $\mathbf p=0$ it changes nothing: $m(\mathbf p)=\phi\pi$ up to terms of order $p^4$, so the physical walker keeps its band edge $\theta_0$ and its effective mass $M$.}
\item{Every momentum component at $\pi/2$ or $3\pi/2$ adds $4w$ to the mass angle. The band edge of the valleys rises by $8w$, that of the copies at $\theta+\pi$ (measured from $\theta=\pi$) by $4w$ or $12w$.}
\item{It keeps the structure of the walk. Because $\mathcal W$ sits at the mirror point, the results of Section~\ref{sec:palindrome} stay exact with $m$ replaced by $m(\mathbf p)$. Because $\cos(2p_a)$ is built from hops by two sites, the sublattices stay separate.}
\end{itemize}

\begin{figure}[htbp]
\centering
\begin{quantikz}[row sep=0.25cm, column sep=0.35cm]
\lstick{coin$_1$} & \gate{R_z(2\phi\pi)} &                          & \gate[3]{D} &                                    & \\
\lstick{$x_0$}    &                      & \gate[3]{\mathrm{QFT}}   &             & \gate[3]{\mathrm{QFT}^\dagger}     & \\
\lstick{$x_1$}    &                      &                          &             &                                    & \\
\lstick{$x_2$}    &                      &                          &             &                                    &
\end{quantikz}
\caption{Circuit diagram of the Wilson letter $\mathcal W$ of Eq.~\eqref{eq:W} for $N=3$: the mass rotation and the factor of the axis $x$. The factors of the axes $y$ and $z$ follow in the same way. QFT is the quantum Fourier transform of the register \cite{nielsenChuang}, after which the register holds the momentum as a binary number $\kappa$, $p_x=-2\pi\kappa/2^N$. $D$ is a diagonal gate (a table as in Figure~\ref{fig:circ_table}) that multiplies the state by $e^{\mp iw[1-\cos(2p_x)]^2}$, with the upper sign where coin$_1$ is $|0\rangle$ and the lower sign where it is $|1\rangle$. Since $\cos(2p_x)$ does not depend on the highest digit of $\kappa$, $D$ acts on $N-1$ qubits of the register.}
\label{fig:circ_wilson}
\end{figure}
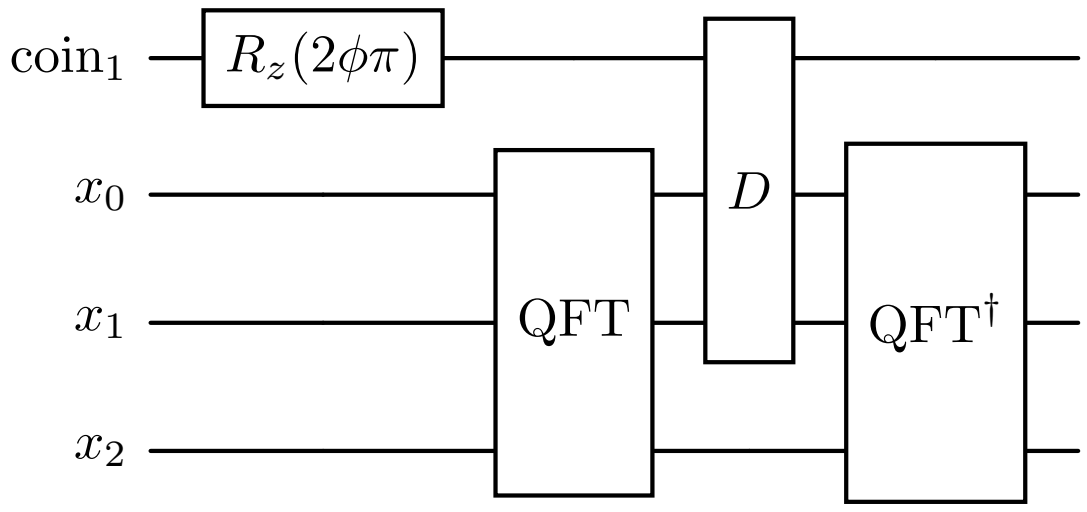

As a quantum circuit, the Wilson letter is a phase that depends on the momentum. Since $m(\mathbf p)$ in Eq.~\eqref{eq:W} is a sum over the three axes, the letter is the mass rotation followed by one factor per axis: a quantum Fourier transform of the position register (about $N^2/2$ gates \cite{nielsenChuang}), a diagonal gate on that register and one coin qubit, and the inverse transform (Figure~\ref{fig:circ_wilson}). The diagonal gate is a table of $2^N$ phases, at the cost of one CNOT gate and one rotation per phase (Section~\ref{sec:potential}). For large $N$ the table can be replaced by arithmetic, as for the potential. In the circuit of Figure~\ref{fig:circ_step}, $\mathcal W$ takes the place of $\Theta$ and acts on the coin and on the three position registers.

Two conditions limit $w$. First, the lift has to exceed the binding energy of a copy, which is of the order $Z^2E_h$. If $m_d$ is the band edge of the lightest copy ($m_d=\theta_0+4w$ for the Wilson letter), we need
\begin{equation}
m_d > \theta_0 + Z^2 E_h .
\label{above}
\end{equation}
The bound states below $\theta_0$ are then those of the physical walker alone. Second, the heaviest copy must stay below a quarter turn, $\phi\pi+12w<\pi/2$. The scalar part contains the mass angle only through its cosine, so a mass angle $m'>\pi/2$ opens the same gap as the smaller angle $\pi-m'$: such a copy comes closer again, and new spurious bound states appear.

Heavy walkers ($\phi$ close to $1/2$) leave little room between the two conditions. The first one then has to be met through resolution: since $E_h=1/(Ma_B^2)$, a finer lattice makes the binding energies small compared with the lift. In $D=3$ we find that the copies no longer bind once $a_B/Z\gtrsim6$ sites. Every hydrogen orbital then appears exactly twice per sublattice, once for each spin state (Section~\ref{sec:hydrogen}).

A nucleus walker, with $\phi$ very close to $1/2$, leaves no room at all. It gets Fourier hops shorter than half a site instead (Section~\ref{sec:fourier}), which have no copies: for $\ell<1/2$, $|\cos(2\ell p_a)|=1$ only at $p_a=0$ (Section~\ref{sec:h2plaser}).

\subsection{Negative-energy states and the band width}
\label{sec:negative}

\begin{figure}[t]
\centering
\begin{tikzpicture}[scale=2.2,
    band/.style={line width=2.4pt, line cap=round},
    gap/.style={line width=0.6pt, densely dashed, gray}]
  \def\thO{55}                    
  \pgfmathsetmacro\ttw{2*\thO}     
  \pgfmathsetmacro\pmh{180-2*\thO} 
  \draw[-{Latex[length=2mm]}, gray] (-1.5,0) -- (1.55,0) node[right, black] {$\mathrm{Re}$};
  \draw[-{Latex[length=2mm]}, gray] (0,-1.45) -- (0,1.5) node[left, black] {$\mathrm{Im}$};
  \draw[gray!40] (0,0) circle (1);
  \draw[band, red!75!black]    (\ttw:1.18) arc[start angle=\ttw, end angle=360-\ttw, radius=1.18];
  \draw[band, violet!80!black] (-\pmh:1)   arc[start angle=-\pmh, end angle=\pmh, radius=1];
  \draw[band, blue!75!black]   (\ttw:0.82) arc[start angle=\ttw, end angle=360-\ttw, radius=0.82];
  \draw[gap] (\pmh:1) arc[start angle=\pmh, end angle=\ttw, radius=1];
  \draw[gap] (-\pmh:1) arc[start angle=-\pmh, end angle=-\ttw, radius=1];
  \draw[thin] (0,0) -- (\ttw:1.18);
  \draw[thin] (0,0) -- (\pmh:1);
  \node[anchor=south east] at (\ttw:1.22) {$2\theta_0$};
  \node[anchor=south west] at (\pmh:1.03) {$\pi-2\theta_0$};
  \node[anchor=north] at (-\ttw:1.26) {$-2\theta_0$};
  \node[anchor=north west] at (-\pmh:1.03) {$-\pi+2\theta_0$};
  \fill (\ttw-5:1.18) circle (0.9pt);
  \fill (\ttw-9:1.18) circle (0.9pt);
  \fill (\ttw-11:1.18) circle (0.9pt);
  \draw[->, thin] (0.30,0.62) node[below, align=center, font=\small] {bound\\[-2pt]$k=2$ states} -- (\ttw-9:1.1);
  \node[red!75!black, anchor=east, align=right] at (150:1.25) {$(+,+)$\\[-2pt]$[2\theta_0,\,2\pi-2\theta_0]$};
  \node[blue!75!black, align=center] at (205:0.45) {$(-,-)$\\[-2pt]same arc};
  \node[violet!80!black, anchor=north west, align=left] at (-18:1.04) {$(+,-)$\\[-2pt]$[-\pi+2\theta_0,\,\pi-2\theta_0]$};
  \node[gray!50!black, align=center, font=\small, anchor=south] at (90:1.55) {gap if $\pi-2\theta_0<2\theta_0$};
\end{tikzpicture}
\caption{Qualitative sketch of the spectrum of two walkers on the unit circle. The total eigenphase is $\theta=\theta_1+\theta_2$, and each ring shows one sign sector:
$(+,+)$ both walkers in the positive band, $(+,-)$ one walker in each band, $(-,-)$ both walkers in the negative band (drawn inside; it covers the same arc as $(+,+)$).
The bound states of two walkers (dots) lie just below $2\theta_0$. They are separated from the $(+,-)$ sector only if $\pi-2\theta_0<2\theta_0$, which is Eq.~\eqref{below} for $k=2$.
Drawn with $\theta_0=55^\circ$.}
\label{newFIgure}
\end{figure}
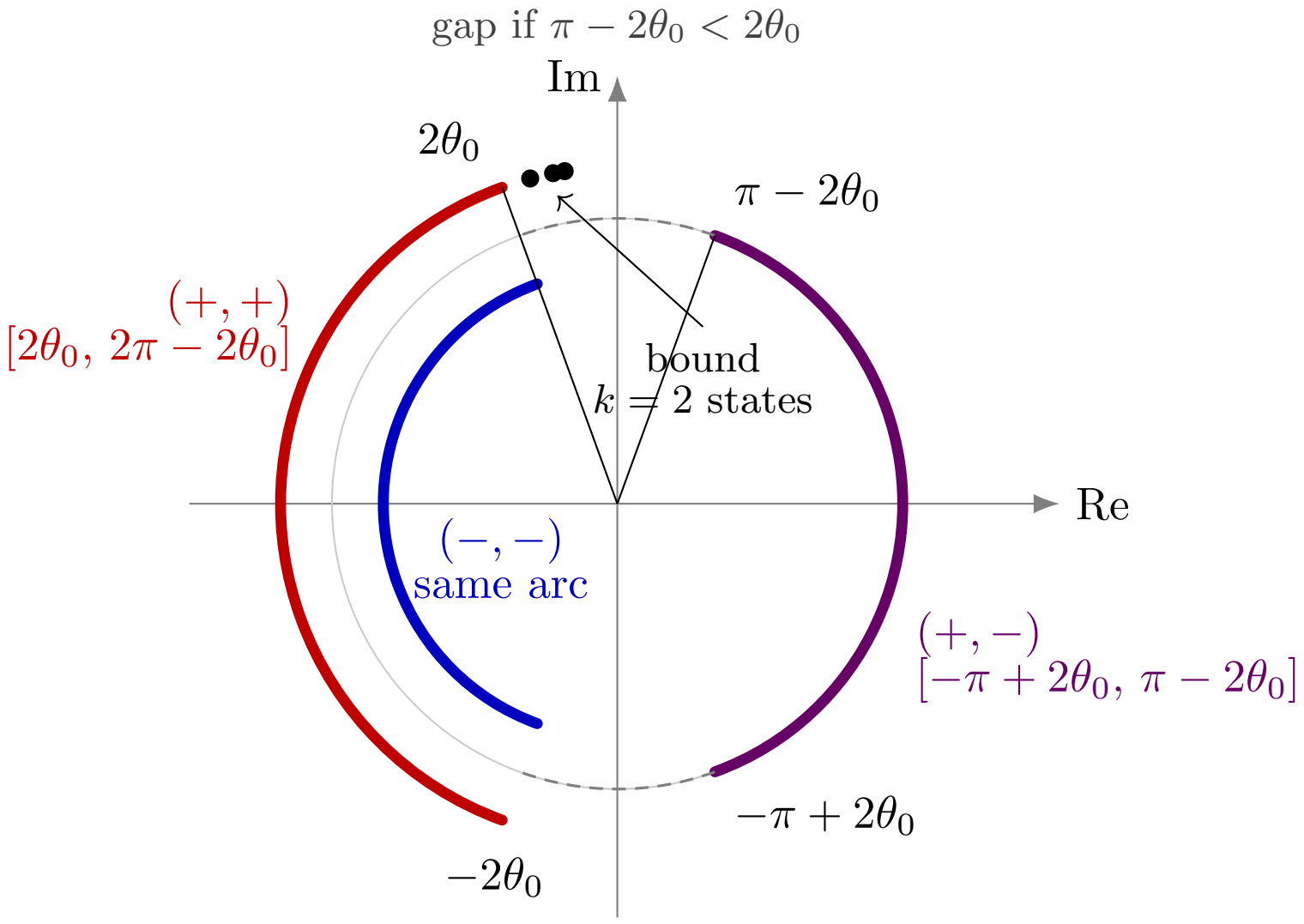

A physical state of $k$ walkers, all at positive energy, can evolve into a state with walkers at negative energy if the two have the same total eigenphase. For $k$ walkers of the same kind this is avoided if
\begin{equation}
(k-1)\theta_{max} - \theta_0 < k \theta_0 , \label{below}
\end{equation}
where $\theta_{max}=\pi-\theta_0$ is the top of the positive band if $\ell\ge1/2$. The left side is the highest total eigenphase with one walker in the negative band, the right side the band edge of $k$ physical walkers (Figure~\ref{newFIgure} for $k=2$). The band width $\theta_{max}-\theta_0=\pi-2\phi\pi$ must therefore be small if we want many walkers: many electrons require heavy walkers.
The lift of the copies is limited by the same band width: the heaviest copy must stay below a quarter turn, $\phi\pi+12w<\pi/2$ (Section~\ref{sec:wilson}), and with $\theta_{max}-\theta_0=\pi-2\phi\pi$ this reads $4w<(\theta_{max}-\theta_0)/6$. With Eqs.~\eqref{above} and \eqref{below} this gives a single condition for the band width of the walk:
\begin{equation}
Z^2 E_h \ll \theta_{max} - \theta_0 <  \frac{2 \phi \pi}{k-1} .
\end{equation}
The Wilson letter helps in two ways. It makes condition \eqref{below} easier to meet: the top of the positive band moves down from $\pi-\theta_0$ to $\pi-\theta_0-4w$, because the most negative values of $\cos(\theta)$ are reached at the copies at $\theta+\pi$. And it removes the coincidence of Section~\ref{sec:wilson}: two walkers in copies at $\theta+\pi$ no longer have the total phase of two physical walkers, but one that is about $8w$ higher.

For walkers of different kinds, with the band edges $\theta_{0,u}=\phi_u\pi$ and the tops of the bands $\theta_{max,u}=\pi-\theta_{0,u}$, condition \eqref{below} has to hold for each walker $u$ that is moved to its negative band while all others sit at the
top of their bands: $\sum_{v\neq u}\theta_{max,v}-\theta_{0,u}<\sum_v\theta_{0,v}$. A heavy nucleus has a narrow band, so nuclei hardly tighten this condition, it is set by the electrons.

\section{Coupling to light}
\label{sec:light}

Two more letters let the walker interact with light: one for a classical field, such as a laser pulse, and one for a single photon.

\subsection{A classical field: the letter \texorpdfstring{$\mathcal A$}{A}}
An electromagnetic wave whose wavelength is much longer than the atom is described by a vector potential $\mathbf A(t)$ that is the same at every site (the dipole approximation). In the Dirac equation it replaces the momentum $\mathbf p$ of a particle of charge $q$ by $\mathbf p-q\mathbf A$. For a field polarised along $x$ the hop operator $e^{-ip_x\alpha_x}$ therefore picks up a factor that acts on the coin only,
\begin{equation}
\mathcal A(t)=e^{-i\chi(t)\,\alpha_x},\qquad \chi(t)=-q\,A(t)/a_B=A(t)/a_B ,
\label{eq:A}
\end{equation}
where $\chi(t)$ is the angle by which the field kicks the coin at the time $t$, $A(t)$ is the vector potential in atomic units, $q=-1$ is the charge of the electron, and the factor $1/a_B$ converts to lattice units. (The opposite sign of $\chi$ describes the mirror image $x\to-x$ of the same experiment.) One such letter stands next to each of the two $\mathcal X$ hops of a step,
\begin{equation}
U(t)=\mathcal{P\,A\,XYZ}\,\Theta\,\mathcal{ZYX\,A}.
\label{eq:Aword}
\end{equation}
With the Wilson letter in place of $\Theta$, the momentum in $m(\mathbf p)$ has to be shifted in the same way.

\begin{figure}[htbp]
\centering
$\mathcal A$\\[2mm]
\begin{quantikz}[row sep=0.25cm, column sep=0.25cm]
\lstick{coin$_2$} & \targ{}   &          & \targ{}   &                   & \targ{}   &          & \targ{}   & \\
\lstick{coin$_1$} & \ctrl{-1} & \gate{H} & \ctrl{-1} & \gate{R_z(2\chi)} & \ctrl{-1} & \gate{H} & \ctrl{-1} &
\end{quantikz}

\vspace{5mm}
$\mathcal V$\\[2mm]
\begin{quantikz}[row sep=0.25cm, column sep=0.25cm]
\lstick{coin$_2$} & \targ{}   &          & \targ{}   &          &          &                &          &          & \targ{}   &          & \targ{}   & \\
\lstick{coin$_1$} & \ctrl{-1} & \gate{H} & \ctrl{-1} &          & \ctrl{1} &                & \ctrl{1} &          & \ctrl{-1} & \gate{H} & \ctrl{-1} & \\
\lstick{$F$}      &           &          &           & \gate{H} & \targ{}  & \gate{R_z(2g)} & \targ{}  & \gate{H} &           &          &           &
\end{quantikz}
\caption{Circuit diagrams of the letters for light. $\mathcal A=e^{-i\chi\alpha_x}$ is a rotation by the kick angle $\chi$ between the two changes of basis of the hop letter in Figure~\ref{fig:circ_step} (seven gates). $\mathcal V=e^{-ig\,\alpha_x\otimes\sigma_x}$ rotates coin$_1$ and the photon qubit $F$ together (eleven gates).}
\label{fig:circ_coin}
\end{figure}
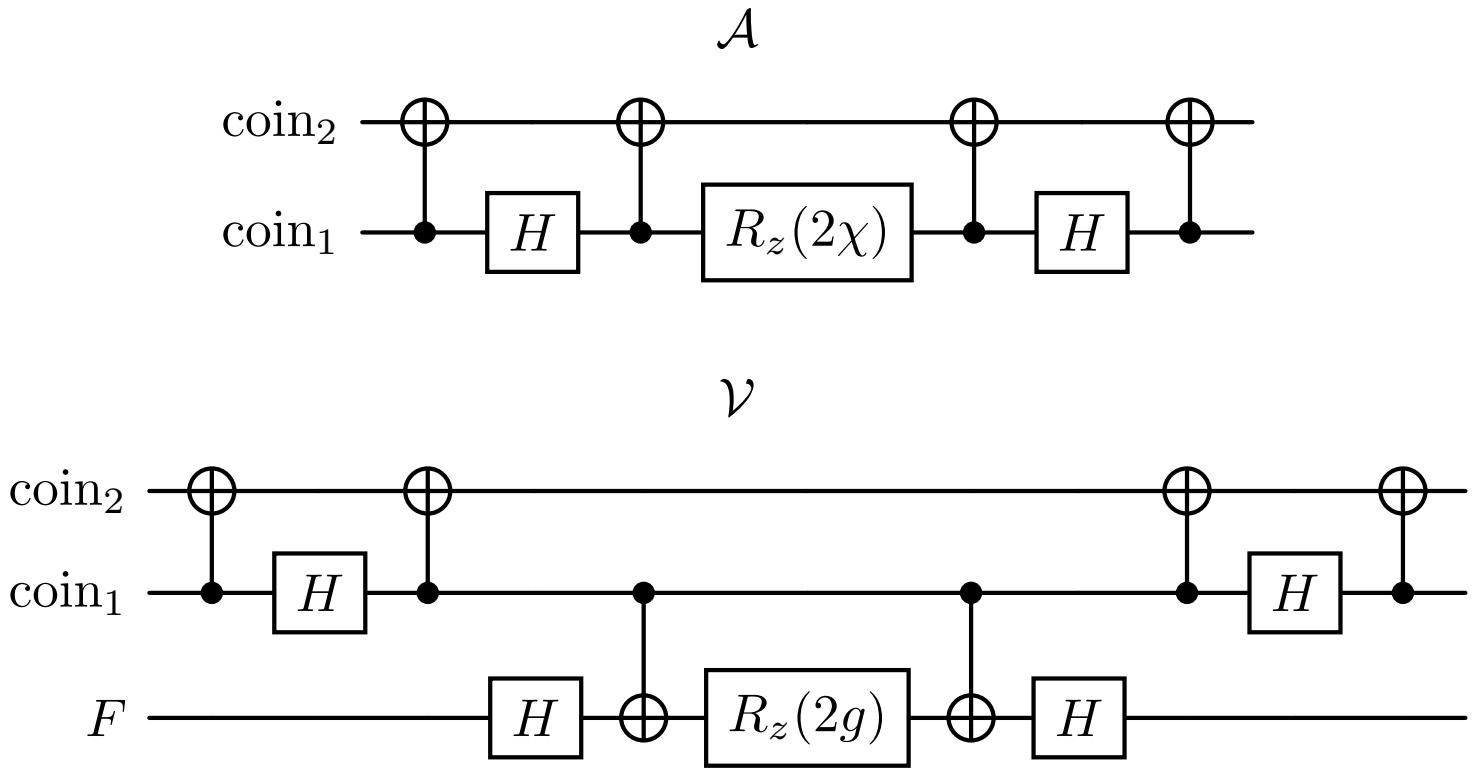

As a quantum circuit, the field letter $\mathcal A$ acts on the coin and does not depend on $N$: it is a rotation of the two coin qubits about $\alpha_x$ (Figure~\ref{fig:circ_coin}). Every walker that couples to the field has its own letters $\mathcal A$. With the Wilson letter, the shift of $p_x$ changes only the table of the axis $x$ (Section~\ref{sec:wilson}): its phases are different in every step.

\subsection{A photon: the letters \texorpdfstring{$\mathcal V$}{V} and \texorpdfstring{$\mathcal F$}{F}}

To let the walker emit or absorb a photon, the number $\chi$ is replaced by an operator on a photon register. In the simplest case we keep a single mode of light with frequency $\omega$, polarised along $x$, that holds at most one photon. It needs one extra qubit $F$: $|0\rangle_F$ means no photon, $|1\rangle_F$ one photon. The vertex letter
\begin{equation}
\mathcal V=e^{-i g\,\alpha_x\otimes\sigma_x}
\label{eq:V}
\end{equation}
gives the walker the same kick as $\mathcal A$ and, in the same move, creates or removes the photon (the last factor, the Pauli matrix $\sigma_x$, acts on the qubit $F$ and flips it). The strength $g$ is the kick angle per letter. The free-photon letter
\begin{equation}
\mathcal F=e^{-i(\omega/2)\,|1\rangle\langle1|_F}
\label{eq:F}
\end{equation}
gives the photon its energy $\omega$, half of it on each side of the hops:
\begin{equation}
U=\mathcal{P\,F\,V\,XYZ}\,\Theta\,\mathcal{ZYX\,V\,F}.
\label{eq:Vword}
\end{equation}
Measuring the qubit $F$ tells whether a photon has been emitted. If it is then reset to $|0\rangle_F$, the photon and its energy have left the system for good.

As quantum circuits, the vertex letter $\mathcal V$ is the rotation of $\mathcal A$ with the photon qubit $F$ as a third qubit (Figure~\ref{fig:circ_coin}), and the free-photon letter $\mathcal F$ is one phase gate on the photon qubit, $P(-\omega/2)$. Neither depends on $N$. Every walker that couples to the photon has its own letters $\mathcal V$. With the Wilson letter, the photon qubit joins the table of the axis $x$ as one more qubit.\\
A single mode only responds to a transition whose energy is known beforehand. If it is not, we use a register of $n+1$ qubits instead of the single photon qubit $F$. One of its qubits, which we still call $F$, says whether a photon is present, and the other $n$ hold the number $j$ of the mode the photon is in, with frequencies $\omega_j=\omega_{min}+j\,\Delta\omega$ for $j=0,\dots,2^n-1$. The letter $\mathcal F$ then is one phase gate on each of these qubits. The letter $\mathcal V$ of Eq.~\eqref{eq:V} acts on the equal superposition of all modes, which takes $n$ controlled Hadamard gates before and after it and $n$ more controls on its rotation. The walker then decays into a band of modes, and the register holds the spectrum of the emitted light. Repeating the measurement and the reset of these qubits lets a simulated atom or molecule relax towards its ground state. We do not use this version in the examples of Section~\ref{sec:results}.

\section{Implementation: quantum gates and classical simulation}
\label{sec:implementation}

\subsection{Gate counts and scaling}
\label{sec:circuits}
A walker in $D=3$ occupies $3N+2$ qubits: three position registers of $N$ qubits each and the two coin qubits. For every letter of this paper, Table~\ref{tab:gates} states how often it occurs in one step and how the number of gates it needs grows with the resolution $N$ and with the number of walkers $k$. We count gates on one and two qubits and Toffoli gates. The circuits of the letters are drawn where the letters are defined (Sections~\ref{sec:bound} to \ref{sec:light}); all of them except the schematic Figure~\ref{fig:circ_pair} were built gate by gate and compared with the definitions of the letters, and they agree to rounding error.

\begin{table}[ht]
\centering
\begin{adjustbox}{max width=\textwidth}
\begin{tabular}{llllll}
\toprule
letter & symbol & in one step & gates for one letter & at $N=8$ & $k$ walkers \\
\midrule
hop & $\mathcal X$, $\mathcal Y$, $\mathcal Z$ & $6$ per walker & $\propto N$ & $6$ Toffoli, $27$ CNOT, & $\times\,k$ \\
 & & & & $6$ helper qubits & \\
Fourier hop & $\mathcal X_\ell$, $\mathcal Y_\ell$, $\mathcal Z_\ell$ & $6$ per walker & $\propto N^2$ & $64$ controlled rotations & $\times\,k$ \\
mass & $\Theta$ & $1$ per walker & $1$ rotation & $1$ rotation & $\times\,k$ \\
Wilson & $\mathcal W$ & $1$ per walker & $\propto N^2$, and $3\cdot2^{N-1}$ phases & $168$ controlled rotations, & $\times\,k$ \\
 & & & & $292$ rotations, $384$ CNOT & \\
potential, nuclei & $\mathcal P$ & $1$ & $2^{3N}$ phases, & $1.7\times10^7$ rotations, & $\times\,k$ \\
 & & & or $\propto N^3$ per nucleus & or $4000$ Toffoli, $2000$ rotations, & \\
 & & & & $56$ helper qubits & \\
potential, pairs & $\mathcal P$ & & $\propto N^2$ per pair & $1200$ Toffoli, $2000$ rotations, & $\times\,k(k-1)/2$ \\
 & & & & $73$ helper qubits & \\
classical field & $\mathcal A$ & $2$ per walker & $7$ gates & $1$ rotation, $4$ CNOT & $\times\,k$ \\
photon vertex & $\mathcal V$ & $2$ per walker & $11$ gates & $1$ rotation, $6$ CNOT & $\times\,k$ \\
free photon & $\mathcal F$ & $2$ & $1$ gate & $1$ rotation & $\times\,1$ \\
\bottomrule
\end{tabular}
\end{adjustbox}
\caption{The letters as quantum gates in $D=3$. Third column: how often the letter occurs in one step of the words of this paper; the Fourier hop letters take the place of the hop letters, and the Wilson letter that of the mass letter. Fourth column: the gates for one letter of one walker, and how their number grows with the number $N$ of position qubits per axis ($\propto$: proportional to, for large $N$; phases: entries of a table, one CNOT gate and one rotation each). Fifth column: the counts for $N=8$, from the circuits as built, rounded to two digits above $1000$ (rotation: a rotation of one qubit by an arbitrary angle; controlled rotation: the same with one control qubit). Last column: the factor for $k$ walkers.}
\label{tab:gates}
\end{table}

Taken together, one step for $k$ walkers needs $k(3N+2)$ qubits, a number of helper qubits that grows like $N$, and a number of gates that grows like $k^2N^2$: the $k(k-1)/2$ pair terms of the potential letter dominate, and all other letters together grow like $kN^2$ for a given set of clamped nuclei. A recently published circuit for the inverse distance \cite{gu} should reduce the cost of the Coulomb interactions notably. A classical computer that follows the same state has to store $2^{k(3N+2)}$ amplitudes and to update every one of them in each step. Its memory and its number of operations therefore grow exponentially with the number of particles, where the qubits of the circuit grow linearly and its gates quadratically. With the resolution they grow like the number of sites, $2^{3N}$ for every particle, where the circuit grows like $N$ and $N^2$. The number of steps is the same in both cases. This is the advantage that \cite{kassal} pointed out for simulations of chemical dynamics on a grid, and no classical method is known that follows the full wave function of interacting particles at a cost that is polynomial in their number. In the number of particles and in the resolution, the circuits of the walk thus scale better than any classical simulation of the same state, in memory and in operations. For the resolution this requires that the phases are computed by arithmetic: with tables the number of gates grows like the number of sites, as it does on a classical computer.

\subsection{Simulating the circuits on classical computers}
\label{sec:numerics}

We implemented the quantum walk $U=\mathcal{P\,XYZ}\, \Theta\, \mathcal{ZYX}$ and its variants as quantum circuits. All results in this paper come from simulations of these circuits on classical computers. In these simulations the potential letter is built by brute force: every site gets its own phase gate with $3N-1$ controls, $2^{3N}$ such gates per walker. For a quantum computer this is far too expensive (in our examples the table of Section~\ref{sec:potential} saves several orders of magnitude), but in a classical simulation a gate with many controls is cheap: it touches only few amplitudes. To show that our quantum walk really does have bound states, and that their properties really are those of the atoms, ions and molecules observed in nature, we want to calculate the eigenvalues and eigenstates for $U$ with $\mathcal P$ being a Coulomb potential. For small enough examples, the quantum circuit representing $U$ can be converted to a complex matrix, and the standard methods of linear algebra can be applied to find the eigenvalues and eigenvectors. For mid-sized, three dimensional problems, e.g. $N=7$, the unitary matrix $U$, when represented on a classical computer, has $2^{46}$ complex entries. Finding the eigenvalues of such a large object with the methods of elementary linear algebra is out of reach, even when a classical computer with sufficient memory to hold the matrix itself in memory is available.
Instead, we can work with state vectors and treat $U$ as sparse operations acting on state vectors: the quantum gates in the circuit are either applied as sparse matrices or as even smaller, custom built objects. To find the eigenstates, we can use an iterative scheme to find states which stay invariant under $U$ (up to a phase). We used Claude Opus 5.5 to design, implement and test such methods.\\
For completeness, we now sketch the idea behind the methods we used, but since it is easy to verify that the solutions really are solutions, this is not essential and will therefore remain a sketch:\\
Given $U$, we can build the Hermitian operator $\mathcal H = \tfrac12 (e^{i \theta_t} U+e^{-i\theta_t}U^\dagger)$, with a target phase $\theta_t < \theta_0$ chosen well inside the mass gap. Then $\mathcal H$ has the same eigenvectors as $U$, and the eigenvalues of $\mathcal H$ are real and lie in the interval $[-1,1]$: an eigenstate with eigenphase $\theta$ has the eigenvalue $\cos(\theta-\theta_t)$. The states closest to $\theta_t$ have the largest eigenvalues, and the bound states are closer to $\theta_t$ than the band states.
If we pick a reasonably large number of random state vectors (the components drawn from normal distributions, so they have overlap with every state of interest) and apply a high degree Chebyshev polynomial of $\mathcal H$ on each of them \cite{zhouSaad}, then states with eigenphases close to $\theta_t$, which are bound states, are amplified, while the others are suppressed. The vectors we obtain approximately span the eigenspace we are interested in, but they tend to have large overlaps with each other and their lengths can differ dramatically. So we make them orthonormal. Then the Rayleigh-Ritz method is applied, which projects the operator $\mathcal H$ onto the subspace spanned by the vectors we obtained from the filter step before. Since in this basis, $\mathcal H$ is small (we might have picked 400 vectors to work with, so this then is a 400 by 400 matrix), it can be diagonalised exactly. The eigenvectors in this basis of vectors of just 400 components are then rotated back to the large space on which $U$ operates. One can then check how clean the resulting vectors are as eigenvectors, simply by applying $U$ once. If the eigenvectors are not exact enough, one repeats the procedure with these vectors as starting vectors, instead of the random ones.\\
For processes in time, such as a laser pulse, no eigenstates of the full problem are needed: the step $U$ is simply applied to the state vector again and again.

\section{Examples}
\label{sec:results}
A huge number of physical and chemical systems can be simulated using Dirac walks with words built from the letters we described in the first part of the paper. In this second part, we present the classically simulated behaviour of four such systems.
All our examples use the simplest palindromic structure with a single central mass letter, and, depending on the example, additional letters for coupling to light. We restrict ourselves to systems in $D=3$, since higher dimensions are of no immediate, practical interest
in our three dimensional physical world. We do not discuss $D<3$, since the palindromic structure is not so important there: in $D=2$ the simplest walk $\mathcal{XY}\Theta$ already has a mass gap. Also, there is a substantial amount of previous literature covering
lower dimensions, for example \cite{meyer,strauch,arnaultDebbasch,huertaAlderete}.

The classical simulation restricts us to no more than two active walkers, but unlike on a quantum computer, gives us access to the full quantum state. This allows us, for example, to visualise the three dimensional, spatial structure of the eigenstates of our hydrogen walk
in Section~\ref{sec:hydrogen}. 
We do not discuss the issues of input and output in a quantum computer implementation in this work. Obviously, some simulations would require ``loading'' a suitable initial state, and reading out results, such as energies or probabilities of final states, requires embedding our circuits in other quantum
circuits. Both are relevant and interesting topics, but outside the scope of what we can treat here.
What we do hope to achieve is to convince the reader that the walks we describe will be useful for simulations of rather general chemical and physical processes, as soon as fault tolerant quantum computers are available.

\subsection{The hydrogen atom in \texorpdfstring{$D=3$}{D = 3}}
\label{sec:hydrogen}
The simplest setup to simulate the hydrogen atom is by one walker, the electron, moving in a central electric potential. To obtain the correct multiplicities of the eigenstates, we use the Wilson letter $\mathcal W$ instead of the simple mass
letter $\Theta$, and we build the hops in the Fourier form of Section~\ref{sec:fourier} with $\ell=1/2$. So the walk we simulate is
\begin{equation}
U=\mathcal P\,\mathcal X_{1/2}\mathcal Y_{1/2}\mathcal Z_{1/2}\,\mathcal W\,\mathcal Z_{1/2}\mathcal Y_{1/2}\mathcal X_{1/2}.
\end{equation}
Our parameter choices are a register of $N=8$ qubits per axis, that is $256$ positions per direction, and a two qubit coin, so the circuit has $26$ qubits in total. The mass angle is $\phi=15/32$, the coupling $\alpha=0.03283$ and the Wilson strength $w=0.0025\,\pi$. 
With $\ell=1/2$ the positions of the register are two sites apart (Section~\ref{sec:fourier}), and we count lengths in sites: the box measures $512$ sites per direction and the Bohr radius is $12$ sites, or six positions. The proton sits on a site with three odd coordinates (Section~\ref{sec:potential}).\\
We computed the lowest eigenstates with the method described in Section~\ref{sec:numerics}, with the results collected in Table~\ref{tab:hydrogen}. 
\begin{table}[h]
     \centering
     \begin{tabular}{lccccc}
     \toprule
     level & states & energy & hydrogen & $\langle r\rangle/a_B$ & hydrogen \\
     \midrule
     $1s$ & $2$ & $-0.5016$ & $-0.5000$ & $1.49$ & $1.5$ \\
     $2s$ & $2$ & $-0.1256$ & $-0.1250$ & $5.97$ & $6$ \\
     $2p$ & $6$ & $-0.1253$ & $-0.1250$ & $4.98$ & $5$ \\
     $3s$ & $2$ & $-0.0571$ & $-0.0556$ & $14.2$ & $13.5$ \\
     $3p$ & $6$ & $-0.0551$ & $-0.0556$ & $12.1$ & $12.5$ \\
     $3d_{z^2},\,3d_{x^2-y^2}$ & $4$ & $-0.0562$ & $-0.0556$ & $11.0$ & $10.5$ \\
     $3d_{xy},\,3d_{xz},\,3d_{yz}$ & $6$ & $-0.0554$ & $-0.0556$ & $10.3$ & $10.5$ \\
     \bottomrule
     \end{tabular}
     \caption{Hydrogen with the Wilson letter, $N=8$, Fourier hop with $\ell=1/2$, $a_B=12$ sites: number of states, energy in units of $E_h$ measured
     from the band edge, and mean distance $\langle r\rangle$ of the electron from the proton.}
     \label{tab:hydrogen}
     \end{table}

\begin{figure}[htbp]
\centering
\includegraphics[width=\textwidth]{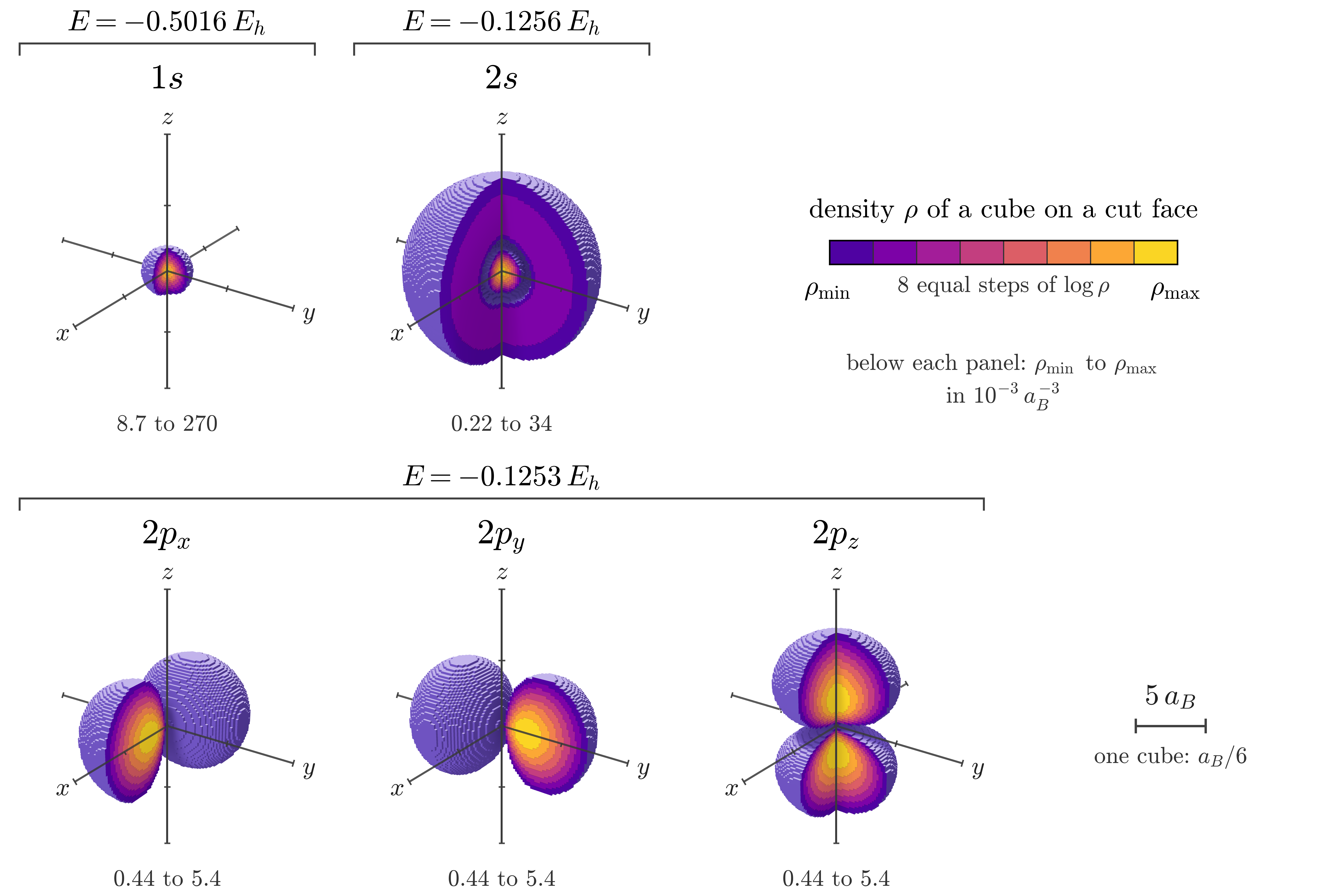}
\caption{Orbitals of the hydrogen walk of Table~\ref{tab:hydrogen} with $n=1$ and $2$, plotted from the data of the classical simulation without interpolation. Every cube is one position of the walker's register and is $a_B/6$ wide. A cube belongs to the orbital if the probability density $\rho$ at its position is at least $\rho_{\min}$, the value for which these cubes hold $70\%$ of the probability; $\rho$ is the density of the two states of an orbital (one per spin state, coin qubits traced out, normalised to one). The cubes with $x>0$ and $y>0$ are removed. On the cut faces the colour shows $\rho$ of each cube, in eight equal steps of $\log\rho$ from $\rho_{\min}$ to the largest value $\rho_{\max}$ of the orbital; both values are printed below each panel in units of $10^{-3}\,a_B^{-3}$. The other faces are lit from the top left. Within a level the states were combined into orbitals of the textbook orientations. The axes cross at the proton and run to $\pm10$ Bohr radii, with a tick every $5$ Bohr radii; $E$ is the energy of the level.}
\label{fig:orbitals}
\end{figure}

\begin{figure}[htbp]
\centering
\includegraphics[width=\textwidth]{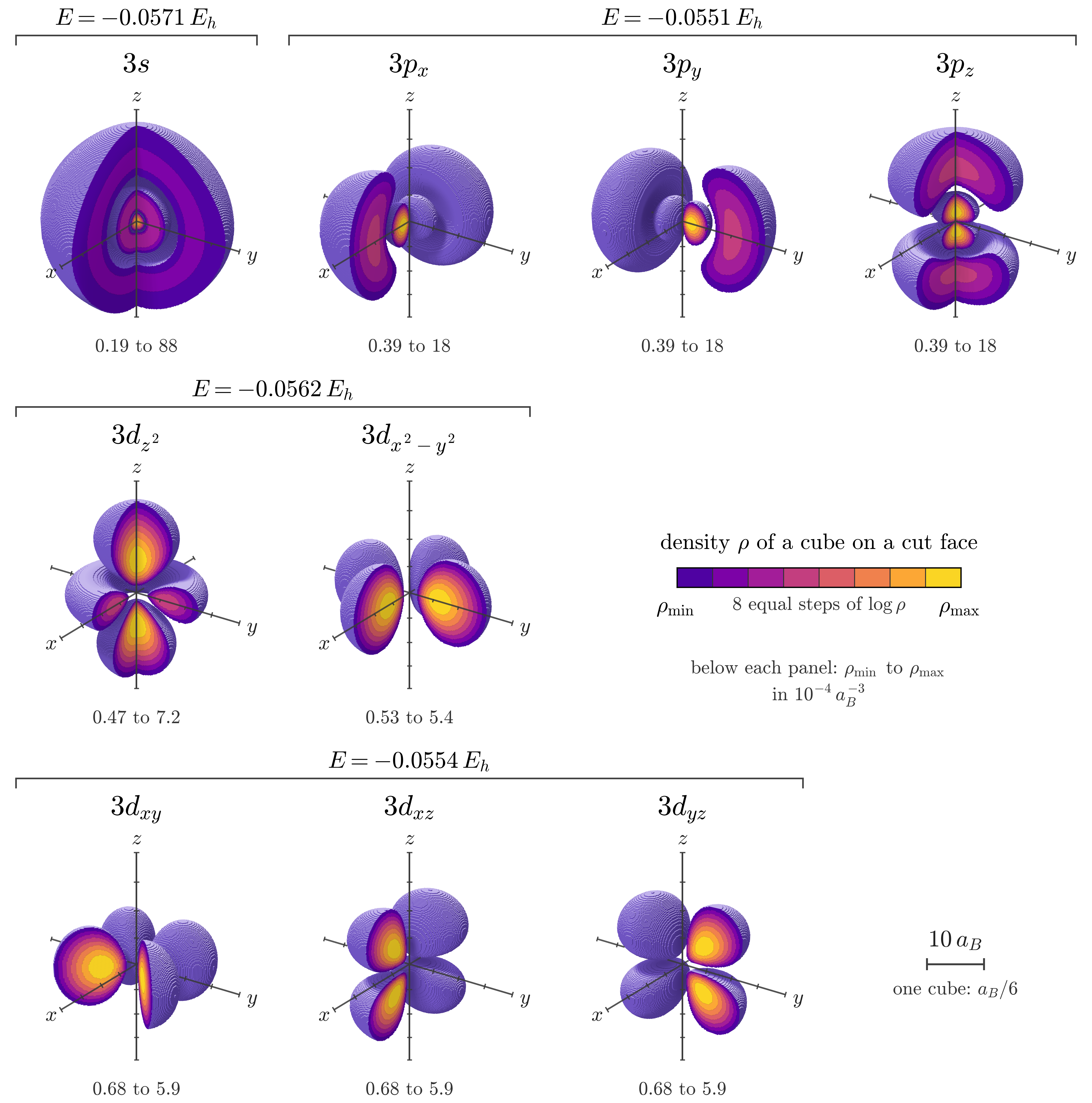}
\caption{As Figure~\ref{fig:orbitals}, for $n=3$; here $\rho_{\min}$ and $\rho_{\max}$ are in units of $10^{-4}\,a_B^{-3}$, and the axes run to $\pm20$ Bohr radii. For $3d_{xy}$ the removed quadrant is turned by $45^\circ$ about the $z$ axis (cubes with $x>|y|$), because the planes $x=0$ and $y=0$ are nodal planes of this orbital. $3d_{z^2}$ and $3d_{x^2-y^2}$ belong to the lower and the other three $3d$ orbitals to the upper part of the split $3d$ level (Table~\ref{tab:hydrogen}).}
\label{fig:orbitals3}
\end{figure}

Our comparison for the energy levels in the table is $-1/(2n^2)$, i.e. non-relativistic hydrogen, where $n$ is the principal
quantum number, since the relativistic corrections to this are smaller than errors from the finite box size and spatial resolution.
Finally, we note that we see fine structure in our results: the six $2p$ states split into a pair ($j=1/2$) and a quartet ($j=3/2$), where $j$ is the total angular momentum of orbital motion and spin. The pair lies lower by $8.41\times10^{-6}\,E_h$. Dirac's formula
gives $\alpha_{\rm fs}^2E_h/32=8.42\times10^{-6}\,E_h$ at the coupling of this walk, $\alpha_{\rm fs}=0.0164$ (in nature, with $\alpha_{\rm fs}=0.0073$, the splitting is $1.7\times10^{-6}\,E_h$). The four states of the quartet agree to $10^{-9}\,E_h$.\\
Finally, Figures~\ref{fig:orbitals} and \ref{fig:orbitals3} show the orbitals we obtained from the eigenstates we found for the walk, as the probability density in three dimensions, with the two coin qubits traced out.\\
The fact that all orbitals come out with the right shape and multiplicity was to be expected. The numerical agreement of the energies of the orbitals with errors well below one percent up to $n=2$, and three percent for $n=3$, where the size of the box has
a notable effect, surprised us, given the small size of the quantum circuit.

\subsection{\texorpdfstring{$2p_x \to 1s$}{2px to 1s} transition with photon emission in hydrogen}
\label{sec:decay}

After analysing the eigenstates and eigenenergies of a walk model for hydrogen, we now use the hydrogen walk dynamically: we simulate the transition $2p_x\to1s$ of a hydrogen atom in $D=3$ with the emission of a photon. We implement the system with one walker in a central
potential, and a photon with a single frequency, tuned to the transition energy. The word is that of Eq.~\eqref{eq:Vword} with the Wilson letter in place of $\Theta$,
\begin{equation}
U=\mathcal{P\,F\,V\,XYZ}\,\mathcal W\,\mathcal{ZYX\,V\,F},
\end{equation}
where the momentum $p_x$ in $m(\mathbf p)$ of the Wilson letter is shifted by the same operator, $g\,\sigma_x$ on the photon qubit $F$, that $\mathcal V$ adds to the two $\mathcal X$ hops (Section~\ref{sec:light}). 

\begin{figure}[ht]
\centering
\includegraphics[width=\textwidth]{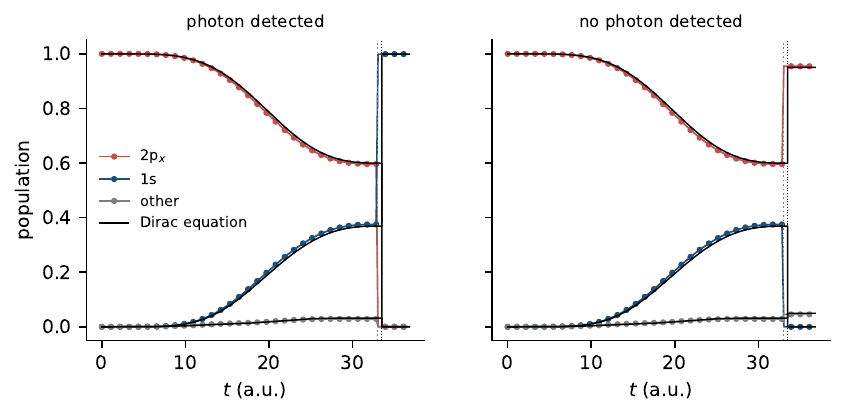}
\caption{Populations of the hydrogen levels during the emission, plotted from the data of the classical simulation of the walk, for a run in which the photon is detected (left) and one in which it is not (right). Thin black lines: Dirac equation (reference). Dotted: measurement and reset of the photon qubit, walk (grey) and reference (black).}
\label{fig:decay}
\end{figure}

Our parameter choices are $N=7$ qubits per axis and two coin qubits for the walker, and one qubit for the photon, so the circuit has $24$ qubits in total. The mass angle is $\phi=15/32$, the coupling $\alpha=0.06566$ and the Wilson strength $w=0.0025\,\pi$.
This is the hydrogen atom of Section~\ref{sec:hydrogen} on a lattice twice as coarse, with a Bohr radius of $6$ sites. The hops are the standard ones, and the proton sits on a site with three odd coordinates (Section~\ref{sec:potential}).
The mode of light is polarised along $x$ and tuned to the energy difference between the $2p_x$ and $1s$ states of the walk, $\omega=0.3808\,E_h$. Its coupling to the walker is switched on and off smoothly, $g(t)=g_{\max}\sin^2(\pi t/\tau)$, with $g_{\max}=0.0250$ radians and $\tau=3016$ steps, which is two periods of the mode.
The coupling is strong, as for an atom in a cavity, so the emission is much faster than in free space.\\
The walker starts in the excited state $2p_x$, and the photon qubit starts empty. At $t=\tau$ the photon qubit is measured and reset.
As the reference we solve the Dirac equation for an electron in the Coulomb field of a point proton, without a lattice and with the speed of light of nature, coupled to the same photon qubit in the same way. Its mode is tuned to the transition energy of hydrogen, $0.375\,E_h$.
The results are collected in Table~\ref{tab:decay} and Figure~\ref{fig:decay}.
\begin{table}[h]
     \centering
     \begin{tabular}{lcc}
     \toprule
      & walk & reference \\
     \midrule
     transition energy $\omega$ ($E_h$) & $0.3808$ & $0.3750$ \\
     probability to find a photon & $0.375$ & $0.369$ \\
     photon found: walker in $1s$ & $0.9989$ & $0.9989$ \\
     no photon found: walker in $2p_x$ & $0.954$ & $0.950$ \\
     \bottomrule
     \end{tabular}
     \caption{The transition $2p_x\to1s$ with the emission of a photon: the walk ($N=7$, $a_B=6$ sites) and the reference (Dirac equation with the speed of light of nature).}
     \label{tab:decay}
     \end{table}

A photon is found in more than a third of the runs. If it is found, the walker is in the $1s$ state: the atom has made the transition, and the photon has carried the energy away. If no photon is found, the walker is almost always still in the $2p_x$ state.
All probabilities agree with the reference to within two percent, and the populations of the levels follow it throughout the emission.

\subsection{The helium atom}
\label{sec:helium}
Helium is our first system with two interacting walkers: the two electrons, in the field of one clamped nucleus of charge $Z=2$. Each electron runs the word of Section~\ref{sec:hydrogen} on its own registers, and one potential letter \eqref{eq:Ppair} acts on both:
\begin{equation}
U=\mathcal P\,\big(\mathcal X_{1/2}\mathcal Y_{1/2}\mathcal Z_{1/2}\,\mathcal W\,\mathcal Z_{1/2}\mathcal Y_{1/2}\mathcal X_{1/2}\big)_1\,\big(\mathcal X_{1/2}\mathcal Y_{1/2}\mathcal Z_{1/2}\,\mathcal W\,\mathcal Z_{1/2}\mathcal Y_{1/2}\mathcal X_{1/2}\big)_2 .
\end{equation}
Our parameter choices are a register of $N=4$ qubits per axis, that is $16$ positions per direction, and two coin qubits for each electron, so the circuit has $28$ qubits in total. The mass angle is $\phi=15/32$, the coupling $\alpha=0.0985$ and the Wilson strength $w=0.0025\,\pi$.
As in Section~\ref{sec:hydrogen} the positions are two sites apart, and we count lengths in sites: the box measures $32$ sites per direction and the Bohr radius is $4$ sites, or two positions.
The lattice is three times coarser than that of hydrogen: a state of two walkers already has $2^{28}$ amplitudes, and one more qubit per axis would multiply this number by $64$.
This lattice does not meet condition~\eqref{above}: the lift $4w$ is a third of $Z^2E_h$, and $a_B/Z$ is two sites, not six. Copies of the electrons can therefore bind, so we compute only the ground state.
The nucleus sits where the proton sits in Section~\ref{sec:hydrogen}. When the two electrons are on the same site, $1/|\mathbf r_1-\mathbf r_2|$ in $\mathcal P$ is replaced by its mean value for two points spread evenly over a cube of edge two sites, $0.941$ per site.\\
We computed the ground state with the operator $\mathcal H$ of Section~\ref{sec:numerics}. Its filter would need hundreds of vectors of this size, so we used the Lanczos method instead, which starts from a single vector and applies $\mathcal H$ to it again and again.
The search was restricted to states that are antisymmetric under the exchange of the two walkers, as electrons require (Section~\ref{sec:several}). The He$^+$ ion on the same lattice, one walker with $Z=2$, serves as the scale for the energy. The results are collected in Table~\ref{tab:helium}.
\begin{table}[h]
     \centering
     \begin{tabular}{lccc}
     \toprule
      & walk & exact & error \\
     \midrule
     He ground state ($E_h$) & $-2.8445$ & $-2.9037$ & $2.0\%$ \\
     He$^+$ ground state ($E_h$) & $-1.9828$ & $-2.0000$ & $0.9\%$ \\
     ratio of the two & $1.4346$ & $1.4519$ & $1.2\%$ \\
     \bottomrule
     \end{tabular}
     \caption{Helium with two Wilson walkers, $N=4$, Fourier hops with $\ell=1/2$, $a_B=4$ sites: ground state energies of the atom and of its ion on the same lattice, measured from the band edge, and the exact non-relativistic values \cite{pekeris}.}
     \label{tab:helium}
     \end{table}

The ground state of the walk is a spin singlet (weight $0.998$), as the ground state of helium must be. On this coarse lattice both energies are too shallow, and their ratio is $1.2\%$ below the exact one.\\
The box of $8$ Bohr radii is needed: in a box half as wide ($N=3$, $22$ qubits) both energies are too deep, and the ratio is $2.6\%$ above the exact one. Doubling the box once more ($N=5$) changes the energy of the ion by $1.6\times10^{-5}\,E_h$. For helium this test needs $34$ qubits, which is beyond our classical simulation.

\subsection{\texorpdfstring{H$_2^+$}{H2+} in a strong laser pulse: an electron walker and a bond walker}
\label{sec:h2plaser}
Our last, and most complex, example simulates the ion H$_2^+$ hit by a strong laser pulse. The electron and the bond length are modelled as walkers, so that the molecule can vibrate, dissociate and ionise. Simulating the bond length as a walker instead of each proton
separately brings the complexity of the problem down to a size we can simulate on a classical computer. The molecule lies along the $x$ direction, which is also the polarisation of the pulse, and we leave out its rotation. The two protons are then mirror images of each other:
they sit at $x=\pm s$ from their midpoint, the centre of the box, and a single walker in $D=1$, the bond walker, carries the coordinate $s$, half the bond length $R=2s$. The position $\mathbf r$ of the electron is measured from the same midpoint.
When $s$ changes, both protons move. The bond walker therefore moves like one particle of mass $2M_p$, where $M_p=1836.15$ electron masses is the mass of the proton. We measure lengths and energies in the atomic units of the reduced mass of the electron, $2M_p/(2M_p+1)$ electron masses. In this unit of mass the bond walker has the mass $2M_p+1$, and the field acts on the electron with the factor $\kappa=(2M_p+2)/(2M_p+1)$. The step is
\begin{equation}
\begin{aligned}
U(t)&=\mathcal P\,\big(\mathcal A(t)\,\mathcal X_\ell\mathcal Y_\ell\mathcal Z_\ell\,\Theta\,\mathcal Z_\ell\mathcal Y_\ell\mathcal X_\ell\,\mathcal A(t+1)\big)_e\,\big(\mathcal X_{\ell_p}\,\Theta_p\,\mathcal X_{\ell_p}\big)_s ,\\
\mathcal P&=\exp\Big(i\alpha\sum_\pm\frac{1}{|\mathbf r\mp s\,\mathbf e_x|}-\frac{i\alpha}{2s}\Big),\\
\mathcal A(t)&=e^{-i\ell\chi(t)\,\alpha_x},\qquad \chi(t)=\kappa A(t)/a_B ,
\end{aligned}
\label{eq:h2plaserword}
\end{equation}
where $\mathbf e_x$ is the unit vector along $x$ and all distances are counted in sites of the electron's lattice. $\mathcal P$ contains the attraction of the electron by the two protons and the repulsion of the protons, as in Eq.~\eqref{eq:Ppair}. $\mathcal A$ is the field letter of Eq.~\eqref{eq:A} for a hop of $\ell$ sites, and
\begin{equation}
A(t)=A_0\,\sin^2(\pi t/T_L)\,\sin(\omega_Lt),\qquad 0\le t\le T_L ,
\end{equation}
is the vector potential of the pulse. The bond walker runs the word $\mathcal X_{\ell_p}\,\Theta_p\,\mathcal X_{\ell_p}$ with the mass letter $\Theta_p=e^{-i\phi_p\pi\beta}$, which is what the word of the electron reduces to for a walker in $D=1$.

Our parameter choices are as follows. The electron has $N=8$, $7$ and $7$ qubits on the axes $x$, $y$ and $z$ and two coin qubits, Fourier hops with $\ell=1/4$ (Section~\ref{sec:fourier}), the mass angle $\phi=0.3805$ and the coupling $\alpha=0.01642$.
The bond walker has seven position qubits and one coin qubit, a grid of its own with points $1/6$ site apart, hops of $\ell_p=1/8$ of this spacing and the mass angle $\phi_p=0.4951$. The circuit has $32$ qubits in total.
The pulse has a wavelength of $400$~nm ($\omega_L=0.1139$ atomic units), six optical cycles ($T_L=331$ atomic units) and a peak intensity of $4\times10^{14}$~W/cm$^2$ ($A_0=0.937$ atomic units). After the pulse the walk runs on without field for $200$ atomic units, which makes $194\,073$ steps in total.
The Bohr radius is six positions of the electron's register, so the box of the electron measures $42.7\times21.3\times21.3$ Bohr radii, and the bond length $R$ runs from $1.06$ to $8.11$ Bohr radii.\\
With hops shorter than half a site, neither walker has copies (Section~\ref{sec:wilson}), so we use the simple mass letters $\Theta$ and $\Theta_p$. For a walker as heavy as the bond walker the Wilson letter could not lift the copies in any case, because its ceiling $\phi\pi+12w<\pi/2$ leaves no room at $\phi_p$ close to $1/2$.
The fine grid and the short hop of the bond walker also give it a band $1.65\,E_h$ wide, enough for vibration and dissociation. On the grid of the electron its band would be too narrow for the molecule to vibrate.
The protons are point charges. The bond axis runs half a site off the lattice lines in $y$ and in $z$, so that a proton never sits on a site of the electron.

\begin{figure}[ht]
\centering
\includegraphics[width=\textwidth]{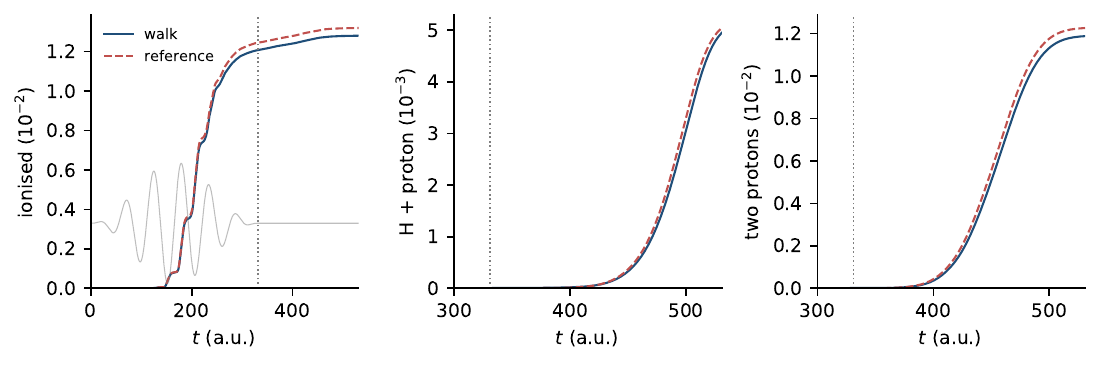}
\caption{H$_2^+$ in a six-cycle pulse of $400$~nm and $4\times10^{14}$~W/cm$^2$, followed by $200$ atomic units without field: fraction of the molecules ionised (left) and dissociated into H and a proton (centre), and the part of the ionised fraction whose two protons have passed $R=7.3$ Bohr radii (right), plotted from the data of the classical simulation of the walk (solid) and of the reference calculation (dashed); the centre and right panels start at $t=300$ atomic units. Grey: the vector potential $A(t)$. Dotted: end of the pulse. The reference solves the time-dependent Schr\"odinger equation for the electron and for $s$ on the walk's grids, with its time step, absorbers and records, and averages the Coulomb potential of each proton over a grid cell; with both protons clamped at $R=2$ Bohr radii its electron is bound $5.8\times10^{-3}\,E_h$ less than in H$_2^+$, that of the walk $5.5\times10^{-3}\,E_h$.}
\label{fig:h2plaser}
\end{figure}

The walk starts near the ground state of the molecule: the bond walker is in the lowest vibrational state, in which the mean bond length is at rest and only its zero-point spread remains, and for each bond length the electron is in its ground state for protons clamped at that distance. We apply the step to this state of $2^{32}$ amplitudes as described in Section~\ref{sec:numerics}.
Absorbers stand in for a larger box, and what they remove is what we measure. The molecule can break up in two ways. In the first, the electron leaves. The part of the state in which the electron is further than $16$ Bohr radii from the centre along $x$ is absorbed, and its probability counts as ionised. In $y$ and $z$ the box is periodic and has no absorber. In the ionised part, the two protons are left with their repulsion alone and fly apart (Coulomb explosion). We follow them further without the electron and record how much of the ionised part has passed $R=7.3$ Bohr radii.
In the second, the bond breaks while the electron stays bound. The part of the state in which the bond length passes $R=7.3$ Bohr radii with the electron still bound is absorbed as well, and its probability counts as dissociated into H and a proton.\\
As the reference we solve the time-dependent Schr\"odinger equation for the electron in three dimensions and for $s$, with the split-step Fourier method, a standard method that involves no walk. It uses the grids, the time step, the pulse and the absorbers of the walk, and a start state built in the same way.
Neither the walk nor the reference separates the motion of the electron from that of the protons. Table~\ref{tab:h2plaser} compares the two at the end of the run, and Figure~\ref{fig:h2plaser} shows how the break-up builds up.
\begin{table}[h]
     \centering
     \begin{tabular}{lccc}
     \toprule
      & walk & reference & ratio \\
     \midrule
     ionised, followed by Coulomb explosion ($\%$) & $1.280$ & $1.319$ & $0.970$ \\
     \quad protons beyond $R=7.3$ Bohr radii ($\%$) & $1.187$ & $1.226$ & $0.969$ \\
     dissociated into H and a proton ($\%$) & $0.495$ & $0.504$ & $0.981$ \\
     remaining ($\%$) & $98.225$ & $98.177$ & $1.000$ \\
     mean bond length $\langle R\rangle$ (Bohr radii) & $2.331$ & $2.354$ & $0.990$ \\
     \bottomrule
     \end{tabular}
     \caption{H$_2^+$ in the laser pulse at the end of the run, $t=531$ atomic units, for the walk and the reference: the fractions of the molecules that are ionised, that have dissociated into H and a proton and that remain, the part of the ionised fraction whose protons have passed $R=7.3$ Bohr radii, and the mean bond length. All fractions are in percent of all molecules.}
     \label{tab:h2plaser}
     \end{table}

The pulse ionises $1.3\%$ of the molecules, in bursts near the maxima of the field, and the walk follows the reference burst by burst. The protons of the ionised molecules fly apart and pass $R=7.3$ Bohr radii only after the pulse; by the end of the run $93\%$ of them have done so, in the walk and in the reference.
A further $0.5\%$ of the molecules dissociate into H and a proton, which is still under way at the end of the run. The remaining $98.2\%$ have not reached an absorber.

The ionised and the dissociated fraction of the walk lie within three percent of the reference, and the mean bond length within one percent. The protons of the walk arrive about $3$ atomic units later than those of the reference: with hops of $\ell_p=1/8$, fast protons move one to two percent too slowly, and hops half as long make this delay four times smaller.

\begin{figure}[ht]
\centering
\includegraphics[width=\textwidth]{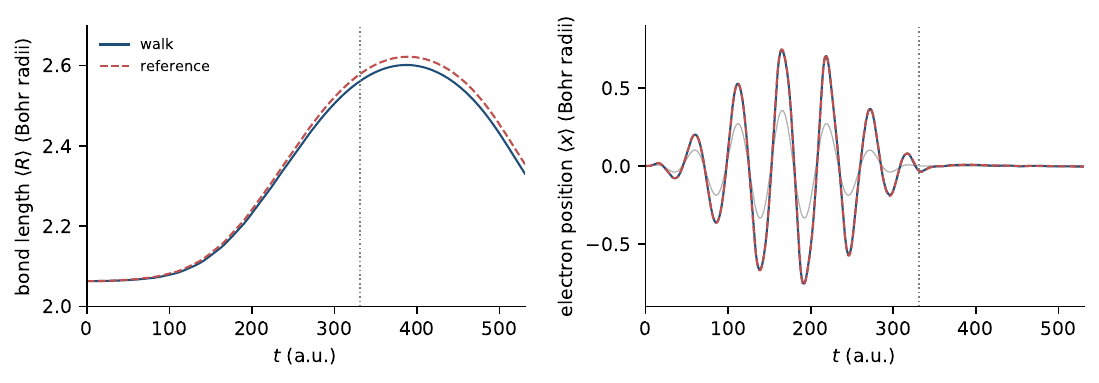}
\caption{H$_2^+$ in the pulse of Figure~\ref{fig:h2plaser}: mean bond length $\langle R\rangle$ (left) and mean position $\langle x\rangle$ of the electron along the bond, measured from the midpoint of the protons (right), plotted from the data of the classical simulation of the walk (solid) and of the reference calculation (dashed). Both are means over the molecules that have not reached an absorber. Grey: the force of the field on the electron, $dA/dt$, in arbitrary units. Dotted: end of the pulse.}
\label{fig:h2pmotion}
\end{figure}

Figure~\ref{fig:h2pmotion} shows the motion behind these numbers. The electron swings along the bond in step with the force of the field, by up to $0.75$ Bohr radii. The bond stretches from $2.06$ to $2.60$ Bohr radii, is longest $56$ atomic units after the end of the pulse and then shortens again; a full vibration takes about $640$ atomic units, longer than the run. Walk and reference differ by at most $0.009$ Bohr radii in the position of the electron and by at most $0.024$ Bohr radii in the bond length.

\clearpage
\section{Conclusions}
We have shown that Dirac walks in three dimensions describe bound states if their word is a palindrome. For a walk with a single mass letter, the palindrome is necessary and sufficient for the correct Dirac dynamics, and it guarantees the mass gap in which bound
states live (Section~\ref{sec:mirror}).
Around the palindrome we assembled a small set of letters, each with its quantum circuit: the potential, the Wilson letter, and the letters for a classical field and for a photon. Simulated on classical computers, circuits of 24 to 32 qubits reproduce the energy
levels and the fine structure of hydrogen, its emission of a photon, the ground state of helium, and the break-up of H$_2^+$ with moving nuclei in a laser pulse (Section~\ref{sec:results}).
In many cases, quantum circuits for the discretised Schr\"odinger equation are an alternative to Dirac walks, see for example \cite{daJornada,eklund,oxford}. The simulations published for such circuits reach hydrogen in two dimensions and the dynamics of helium in three \cite{oxford}. To the best of our knowledge, our results are the first, for any kind of quantum circuit approach, which produce in three dimensions the orbitals of hydrogen, a transition between them or a molecule with moving nuclei. Where the coupling of the spin to the orbital motion matters, we know of no alternative with one register per particle.

Nothing in this construction is limited to the one or two walkers of our examples. Nuclei can be walkers as well, every pair of walkers interacts through the same potential letter, and each further walker adds only $3N+2$ qubits, while the
number of gates of a step grows with the number of pairs (Section~\ref{sec:circuits}). A classical computer needs $2^{3N+2}$ times more memory for each further walker, which is why our own simulations end at two. Larger systems need finer lattices for nuclei of higher charge
and larger mass angles for more electrons (Sections~\ref{sec:wilson} and \ref{sec:negative}), and methods to prepare the initial state and to read out the result, which we did not treat. The first simulations on fault tolerant quantum computers will presumably involve only
a few walkers. But the same word and the same letters apply to any number of them. We therefore expect that the walks described here can become the foundation for simulations of many fully interacting particles, and eventually for dynamical simulations of chemical reactions
between several atoms, each with several electrons.

\section*{Acknowledgements}
We gratefully acknowledge support from the hessian.AI Service Center (funded by the German Federal Ministry of Research, Technology and Space, BMFTR, grant no. 16IS22091) and the hessian.AI Innovation Lab (funded by the Hessian Ministry for Digital Strategy and Innovation,
grant no. S-DIW04/0013/003).\\
The theoretical work presented in this manuscript, as well as the writing of the manuscript, was executed by the authors with AI assistance from Claude Opus 5.5 and Claude Fable 5.2. 
All work related to the examples in Section~\ref{sec:results} of the manuscript relied heavily on Claude Opus 5.5 and Claude Fable 5.2, in particular for code generation, data analysis and visualisation.

\end{document}